\documentclass[11pt,a4paper]{article}
\usepackage[T1]{fontenc}
\usepackage[utf8]{inputenc}
\usepackage{lmodern,microtype}
\usepackage[margin=25mm]{geometry}
\usepackage{amsmath,amssymb,mathtools}
\usepackage{booktabs,array}
\usepackage{graphicx,tikz}
\usetikzlibrary{decorations.pathmorphing}

\tikzset{
  AdS boundary/.style={draw=black!55,line width=.65pt},
  source leg/.style={decorate,decoration={snake,amplitude=.42mm,segment length=2.7mm}},
  collective line/.style={dashed,line width=.75pt},
  pics/seagull/.style={code={
    \draw[collective line] (0,0) .. controls (-1.0,1.5) and (1.0,1.5) .. (0,0);
    \fill (0,0) circle (2pt);
    \node[above,font=\small] at (0,1.14) {$D_{\delta\mu}$};
  }},
  pics/tadpole/.style={code={
    \draw[collective line] (0,0) -- (0,.48);
    \draw[collective line] (0,.48) .. controls (-.95,1.70) and (.95,1.70) .. (0,.48);
    \fill (0,0) circle (2pt);
    \fill (0,.48) circle (2pt) node[right=2pt,font=\small] {$j_3$};
    \node[above,font=\small] at (0,1.40) {$D_{\delta\mu}$};
  }}
}
\usepackage{caption}
\usepackage[numbers,sort&compress]{natbib}
\usepackage[colorlinks=true,linkcolor=blue!45!black,citecolor=blue!45!black,
  urlcolor=blue!45!black]{hyperref}
\hypersetup{pdftitle={Correlation functions in holographic ensembles},
  pdfauthor={Jesse van Muiden}}
\numberwithin{equation}{section}
\newcommand{\dd}{\mathrm{d}}
\newcommand{\rme}{\mathrm{e}}
\newcommand{\rmi}{\mathrm{i}}
\newcommand{\lp}{\ell_{p}}
\newcommand{\Ai}{\operatorname{Ai}}

\newcommand{\vol}{\operatorname{vol}}
\newcommand{\cT}{c_T}
\newcommand{\cF}{\mathcal F}
\newcommand{\avN}[1]{\langle #1\rangle_N}
\newcommand{\avmu}[1]{\langle #1\rangle_\mu}
\newcommand{\bigavN}[1]{\bigl\langle #1\bigr\rangle_N}
\newcommand{\sfm}{\mathsf m}
\newcommand{\Var}{\operatorname{Var}}

\title{\bfseries Correlators in Two Holographic Ensembles}
\author{\href{mailto:jvanmuid@ic.ac.uk}{Jesse van Muiden}\\[5mm]{\normalsize Abdus Salam Centre for Theoretical Physics, Imperial College London}\\{\normalsize Prince Consort Road, London SW7 2AZ, UK}}
\date{}

\begin{document}
\maketitle
\begin{abstract}
	We study how the choice of holographic ensemble, fixing either the flux quantum $N$ or its conjugate holonomy $\mu$, affects local correlators. On $\mathrm{AdS}_4\times S^7/\mathbb Z_k$ we compute the two-point function of metric fluctuations, corresponding on the boundary to the stress-tensor two-point function in the canonical and grand canonical ensemble.  In this case the difference between ensembles comes at order $(L/\ell_p)^0$, and arises from two one-loop diagrams involving a collective holonomy mode. The same diagrams correct the cubic graviton vertex. We reproduce the first two subleading corrections from the bulk in agreement with ABJM localization. Connected four-point functions distinguish the ensembles already at tree level, when a single holonomy line can join two quadratic vertices. At fixed $\mu$, rank fluctuations lead to a violation of cluster decomposition. Requiring cluster decomposition at fixed $N$ imposes nontrivial constraints on the grand canonical correlators. We show that the ensemble differences at the orders studied here leave the eleven-dimensional flat-space amplitude unchanged.
\end{abstract}

\newpage

\tableofcontents

\section{Introduction}

In holography, the rank $N$ of a boundary gauge theory is determined by a quantized bulk flux. Fixing the conjugate gauge potential instead sums over flux sectors, giving an ensemble of boundary theories at fixed chemical potential $\mu$ conjugate to $N$. Doing so, can surprisingly simplify the bulk analysis \cite{Gautason:2025plx}. This proposal of studying holography in a grand canonical ensemble has been tested extensively in the context of AdS$_4$ compactifications of M-theory \cite{Gautason:2025per,Gautason:2025plx,vanMuiden:2026nsp,Bobev:2026gir,BenettiGenolini:2026cyc,Beccaria:2026zjj,Tseytlin:2026dhy}, in the context of AdS$_5$ backgrounds of type IIB string theory \cite{vanMuiden:2026lno,vanMuiden:2026mrk}, and was motivated from worldsheet string theory results in AdS$_3$  \cite{Kutasov:1999xu,Kim:2015gak,Eberhardt:2020bgq,Aharony:2024fid}. Here we explicitly study how local correlators are affected by the choice of ensemble, with the duality between the ABJM theory and M-theory on AdS$_4 \times S^7/\mathbf{Z}_k$ as case study. ABJM theory \cite{Aharony:2008ug} provides a particularly interesting case study as its supersymmetric (sphere) partition function is particularly rich and accessible through localization at finite $N$. Writing $F_N[s]=-\log Z_N[s]$ and $J_\mu[s]=\log Z_\mu[s]$ for the canonical free energy and grand canonical potential, with supersymmetric background sources $s$, their perturbative expressions are conjectured to take the form \cite{Marino:2011eh,Marino:2012az,Bobev:2022jte,Hristov:2022lcw}
\begin{equation}
\begin{aligned}
 F_N[s]&=-\log\Ai\!\left[\frac{N-\mathcal B(s)}{\mathcal C(s)^{1/3}}\right]-\mathcal A(s)+\frac13\log\mathcal C(s)+\mathcal O(\rme^{-\sqrt N})\,,\\
 J_\mu[s]&=\frac{\mathcal C(s)}{3}\mu^3+\mathcal B(s)\mu+\mathcal A(s)+\mathcal O(\rme^{-\mu})\,.
 \label{eq:intro-potentials}
\end{aligned}	
\end{equation}
The coefficients $\mathcal C(s)$, $\mathcal B(s)$ and $\mathcal A(s)$ depend on the Chern--Simons level $k$ and the sources, but not on $N$ or $\mu$. In what follows we will restrict our analysis to the perturbative sector.

To exemplify the difference in bulk ensembles, let us first present the conformal, undeformed, background. In this case the perturbative boundary QFT potentials have been computed exactly from localization. In terms of the bulk variables, with $L$ the $\mathrm{AdS}_4$ radius and $k$ the order of the orbifold, the renormalized classical two-derivative action at fixed three-form holonomy equals \cite{Gautason:2025plx}
\begin{equation}
 -S_{11\mathrm d}^{(0)}=\frac{2}{3\pi^2k}\left(\frac L\lp\right)^9=\frac{\mathcal C_0}{3}\mu^3 = J_\mu^{\mathrm{cl}}[0]\,,\qquad \mathcal C_0=\frac{2}{\pi^2k}\,.
 \label{eq:intro-tree}
\end{equation}
The classical canonical free energy instead equals $F_N^{\mathrm{cl}}[0] = \frac{\pi\sqrt{2k}}{3}N^{3/2}$, which is not the same when translating to $L/\ell_p$. At two-derivative order, flux quantisation and the three-form holonomy equal
\begin{equation}
  N=\frac{2}{\pi^2k}\left(\frac L\lp\right)^6+\mathcal O(1)\,,\qquad \mu=\left(\frac L\lp\right)^3\,.
 \label{eq:intro-round-dictionary}
\end{equation}
To instead match the free energy one is to add a boundary Legendre term which on-shell equals $N\mu$ and combines with the original action to give the leading fixed-flux free energy $\frac{4}{3\pi^2k}(L/\lp)^9$. The eight-derivative bulk correction reproduces the linear term $\mathcal B_0\mu$ in the grand canonical potential, with $\mathcal B_0=k/24+1/(3k)$ \cite{Bobev:2026gir,BenettiGenolini:2026cyc} (see also \cite{Herderschee:2026aub,Bobev:2026nuh,Sethi:2026dsh} for a recent study of the eight derivative supersymmetric invariants directly in ten and eleven dimensions). 

The absence of $1/\mu$ corrections is in all likelihood a result of supersymmetry, and would be very interesting to prove this directly in the bulk. There are known supersymmetric corrections of fourteen-derivative order, such as the supersymmetric completion of the $D^6 R^4$ term \cite{Green:2005ba}, which would scale as a $1/\mu$ correction. The fact that they do not contribute to the partition function could be a result of such higher derivatives being exact with respect to a background supercharge. This would remove their contribution to the grand potential, but would allow them to contribute to local correlators. Interestingly, we will find that the connected stress-tensor four-point function indeed receives a $1/\mu$ correction at separated points, whereas the polynomial dependence of the grand canonical potential on $\mu$ for supersymmetric deformations requires such contributions to cancel in the corresponding integrated correlators.

At fixed sources $s$, the partition functions in the two ensembles are related by
\begin{equation}
 Z_\mu[s]=\sum_{N\geq0}\rme^{\mu N}Z_N[s]\,,\qquad Z_N[s]=\int_{C_\mu}\frac{\dd\mu}{2\pi\rmi}\,\rme^{J_\mu[s]-N\mu}\,.
 \label{eq:intro-transform}
\end{equation}
Here $C_\mu$ is the perturbative Bromwich contour obtained by unfolding the holonomy contour and its large-gauge images. The kernel is trivial for the $S^3$ boundary~\cite{Bobev:2026gir}. At any fixed sources $s$ we denote the mean rank by $\bar N\equiv\langle N\rangle_\mu=\partial_\mu J_\mu[s]$. On the round sphere we assume that $\mu=(L/\lp)^3$ holds throughout the perturbative expansion, giving
\begin{equation}
 \bar N=\partial_\mu J_\mu^{\mathrm{pert}}[0]
 =\mathcal C_0\mu^2+\mathcal B_0
 =\mathcal C_0\left(\frac L\lp\right)^6+\mathcal B_0\,.
	 \label{eq:intro-corrected N}
\end{equation}
The curvature contribution to this shift was partially computed in~\cite{Bergman:2009zh}. When we integrate over the holonomy of $A_3$ in~\eqref{eq:intro-transform}, the linear term in the exponent is $-(N-\mathcal B_0)\mu$~\cite{Gautason:2025plx}. For fixed integer flux $N$, the saddle condition $N=\bar N$ determines the reference holonomy $\mu_0$. On the round sphere this gives $N-\mathcal B_0=\mathcal C_0\mu_0^2=\mathcal C_0(L/\lp)^6$.

Operator expectation values follow by transforming partition functions with insertions, for example in the case of line operators which were studied in the boundary theory in the grand canonical ensemble in detail in \cite{Klemm:2012ii}. Their simpler grand canonical form also motivated a conjecture of one-loop exactness for M2-brane worldvolume partition functions \cite{Gautason:2025plx}, supported by vanishing two-loop corrections for line operators \cite{Beccaria:2026zjj} and the $S^3/\mathbb Z_k$ membrane instanton \cite{Tseytlin:2026dhy}.
\subsection*{$c_T$ at fixed $N$ and fixed $\mu$}
These tests of the holographic ensemble proposal for partition functions and line operators motivate studying its consequences for local correlation functions. This question is particularly relevant to the holographic bootstrap, which reconstructs bulk interactions and amplitudes from boundary correlation functions \cite{Heemskerk:2009pn,Penedones:2010ue,Aharony:2016dwx,Zhou:2017zaw,Chester:2018lbz}. Localization and crossing symmetry have made this programme precise for higher-derivative corrections and quantum effects in M-theory, see for example \cite{Agmon:2017xes,Chester:2018aca,Binder:2018yvd,Alday:2021ymb,Alday:2022rly,Chester:2023qwo,Chester:2024bij,Chester:2025jxg}. The existing fixed-$N$ CFT results provide definite observables and our question is how their bulk interpretation changes when the three-form holonomy, rather than its conjugate flux, is held fixed.

One of the most basic examples to study is the stress-tensor two-point function in the full $U(N)_k\times U(N)_{-k}$ ABJM theory. Its coefficient $c_T$ can be computed by integrating the correlator, or equivalently by differentiating the potentials in~\eqref{eq:intro-potentials} with respect to the squashing parameter $b$ (with $b=1$ the round sphere). We use the normalization of $c_T$ in~\cite{Binder:2018yvd,Chester:2020jay,Chester:2021gdw} such that
\begin{equation}
 \langle c_T\rangle_N=\left.\frac{32}{\pi^2}\operatorname{Re}\partial_b^2F_N(b)\right|_{b=1}\,,\qquad \langle c_T\rangle_\mu=-\left.\frac{32}{\pi^2}\operatorname{Re}\partial_b^2J_\mu(b)\right|_{b=1}\,,
 \label{eq:intro-ct-derivatives}
\end{equation}
computed at fixed $N$ and $\mu$, respectively. Explicitly this means that the derivative also acts on the shift in the $\bar N$ in \eqref{eq:intro-corrected N}, which generically does depend on the background sources and thus the squashing parameter. The grand canonical quantity is an ensemble average, and should not be identified with the central charge of a single CFT. And to the best of our knowledge the second equality cannot be directly credited to a Ward identity in the grand canonical ensemble while the first equality can. What we argue however is that in the bulk their difference is not that different, both quantities arise from a two-point function of metric fluctuations, for which however different loop corrections contribute depending on the choice of ensemble. 

To evaluate~\eqref{eq:intro-ct-derivatives} we need the squashing dependence of $\mathcal C(b)$, $\mathcal B(b)$, and $\mathcal A(b)$. Matching the Airy asymptotics to the squashed-sphere free energy computed in four-dimensional higher-derivative supergravity~\cite{Bobev:2020egg,Bobev:2021oku} fixes the first two coefficients. They agree with the zero-mass limit of the more general Airy formula proposals~\cite{Hristov:2021qsw,Bobev:2022jte,Bobev:2022eus,Hristov:2022lcw,Bobev:2025ltz}. Recent bulk analyses reproduced the $\mathcal B(b)$ coefficient directly in the $\mu$-ensemble \cite{Bobev:2026gir,BenettiGenolini:2026cyc,Bobev:2026nuh}, and an expression for the constant term $\mathcal A(b)$ \cite{BenettiGenolini:2026kjy}. With $Q=b+b^{-1}$, the definition $\bar N=\partial_\mu J_\mu(b)$ and the assumed classical holonomy--radius relation give\footnote{The $Q$ dependence of the holonomy follows from supersymmetric regularization of the boundary integral of the three-form.}
\begin{equation}
 \begin{aligned}
 \mathcal C(b)\mu^2&=\bar N-\mathcal B(b)\,,\qquad \mu=\frac{Q^2}{4}\left(\frac L\lp\right)^3\,.
 \end{aligned}
 \label{eq:intro-squashed-dictionary}
\end{equation}
At fixed $L$ the factors of $Q$ cancel in $\mathcal C(b)\mu^2=\mathcal C_0(L/\lp)^6$, so $\bar N$ depends on the squashing only through $\mathcal B(b)$. The relevant coefficients are
\begin{equation}
 \mathcal C(b)=\frac{32}{\pi^2kQ^4}\,,\qquad \mathcal B(b)=\frac{k}{24}-\frac{2}{3k}+\frac{4}{kQ^2}\,,\qquad \mathcal A(k,b)=\left.\partial_s\zeta_{\mathcal K_{k,b}}(s)\right|_{s=0}\,.
 \label{eq:intro-squashing-coefficients}
\end{equation}
The last expression is the conjectured proposal in~\cite{BenettiGenolini:2026kjy}. For our interest below we will not explicitly need the form of this expression, we can instead use the supersymmetric Ward identities provided in \cite{Binder:2018yvd,Chester:2021gdw}. In particular,
\begin{equation} 
	a_k\equiv\left.\partial_b^2\mathcal A(k,b)\right|_{b=1}=-k^2A_{}''(k)\,,
\end{equation}
where the round-sphere constant map function equals \cite{Marino:2011eh,Hatsuda:2014vsa} 
\begin{equation}
 \begin{aligned}
 A_{}(k)&=\mathcal A(k,1)=\frac{2\zeta(3)}{\pi^2k}\left(1-\frac{k^3}{16}\right)+\frac{k^2}{\pi^2}\int_0^\infty\dd x\,\frac{x\log(1-\rme^{-2x})}{\rme^{kx}-1}\,.
 \end{aligned}
 \label{eq:intro-constant-map}
\end{equation}
In~\eqref{eq:intro-ct-derivatives} we differentiate $F_N(b)$ at fixed $N$ and $J_\mu(b)$ at fixed $\mu$. Defining $x=\mathcal C_0^{-1/3}(N-\mathcal B_0)$, we obtain as in \cite{Chester:2020jay}
\begin{equation} \label{eq:intro-ct-exact}
\begin{aligned}
 \langle c_T\rangle_N&=\frac{32}{\pi^2}\left[-a_k-\frac43 - \left(\frac43 x +\frac2k \mathcal C_0^{-1/3}\right)\frac{\Ai'(x)}{\Ai(x)}\right]\,,\\
 \langle c_T\rangle_\mu&=\frac{256\mu^3}{3\pi^4k}+\frac{64\mu}{\pi^2k}-\frac{32a_k}{\pi^2}\,.
\end{aligned}	
\end{equation}
The polynomial dependence of $\langle c_T\rangle_\mu$ on $\mu$ was conjectured more generally in~\cite{Gaiotto:2020vqj} for protected sphere correlators in the grand canonical ensemble. After taking the source derivatives, we match the ensembles at $b=1$ by setting $N=\bar N$ at $\mu=\mu_0$. Using~\eqref{eq:intro-corrected N} to expand~\eqref{eq:intro-ct-exact} at large $\mu_0=(L/\lp)^3$ gives
\begin{equation}
	\begin{aligned}
 \langle c_T\rangle_{\bar N} &=\frac{256}{3\pi^4k}\left(\frac L\lp\right)^9+\frac{64}{\pi^2k}\left(\frac L\lp\right)^3-\frac{32(a_k+1)}{\pi^2} + \mathcal O((L/\lp)^{-6}) \,,\\
 \langle c_T\rangle_{\mu_0}&=\frac{256}{3\pi^4k}\left(\frac L\lp\right)^9+\frac{64}{\pi^2k}\left(\frac L\lp\right)^3-\frac{32a_k}{\pi^2}\,.
 \label{eq:intro-ct-radius}
\end{aligned}
\end{equation}
Their difference therefore begins at order $(L/\lp)^0$, with 
\begin{equation}
	\langle c_T\rangle_{\bar N} - \langle c_T\rangle_{\mu_0}=-32/\pi^2+ \mathcal O((L / \ell_p)^{-6}) \,.
 \label{eq:intro-ct-difference}
\end{equation}
We compute this difference in the bulk from Witten diagrams for two external gravitons. Fixing the electric flux allows the boundary holonomy of the three-form to fluctuate. We call this global fluctuation the collective mode. Expanding the bulk action for the metric, scalar and three-form determines its propagator and its couplings to the gravitons. At two-derivative order the seagull and tadpole diagrams contribute $-64/\pi^2$ and $32/\pi^2$, respectively, reproducing~\eqref{eq:intro-ct-difference}. We then compute the first two subleading terms from the eight-derivative correction to the tadpole and the two-loop diagrams of the two-derivative theory.
\subsection*{Higher-point functions}
For operators with vanishing one-point functions, the transform~\eqref{eq:intro-transform} acts linearly on two- and three-point functions. Products of lower-point functions first enter at four points. As we will see, at two-derivative order the scaling symmetry of the bulk action fixes the holonomy dependence of all tree diagrams for sources invariant under the rescaling. Write $F_N^{(0)}\equiv F_N^{\mathrm{cl}}[0]=2N^{3/2}/(3\sqrt{\mathcal C_0})$ and $\cF[s]\equiv F_N^{\mathrm{cl}}[s]/F_N^{(0)}$. Projecting just the classical grand potential to fixed flux, up to source independent contributions, gives
\begin{equation}
 J_\mu^{\mathrm{cl}}[s]=\frac{\mathcal C_0\mu^3}{3}\,\cF[s]^{-2}\,,\qquad
 \left.F_N[s]\right|_{\mathcal A=\mathcal B=0}=F_N^{(0)}\,\cF[s]-\frac12\log\cF[s]+\frac{5}{72\,F_N^{(0)}\,\cF[s]}+\ldots\,.
 \label{eq:intro-functionals}
\end{equation}
This expansion thus encodes the tree-level, one-loop and two-loop contributions of the holonomy mode to arbitrary connected $n$-point functions in the two-derivative theory. For two transverse traceless (TT) metric sources, the logarithm reproduces the one-loop shift $-32/\pi^2$ in~\eqref{eq:intro-ct-difference}, and the $1/\mathcal F$ term gives the two-loop contribution~\eqref{eq:two-loop-collective}. Figure~\ref{fig:npoint-diagrams} shows how the same one-loop diagrams correct the cubic graviton vertex.

We find that at four points, a single holonomy line can join two quadratic vertices already at tree level. This diagram has an interesting physical interpretation. At fixed holonomy, fluctuations of the rank correlate two pairs of operators even at arbitrarily large separation, leading to a violation of cluster decomposition. For the stress-tensor multiplet, the coefficient of this contribution relative to the disconnected correlator is $192/(\pi^2\avmu{c_T})$ at leading order. At fixed flux, the holonomy exchange diagram precisely cancels this contribution, restoring cluster decomposition. In the grand canonical ensemble, this contribution conserves momentum separately within each pair of operators and therefore drops out of the flat-space limit at generic momenta, leaving the eleven-dimensional scattering amplitude \cite{Chester:2018aca} unchanged.

At subleading order, we find that rank fluctuations generate a $1/\mu$ correction to the connected stress-tensor four-point function at separated points. Remarkably, the conjectured polynomial dependence of the grand potential on $\mu$ for supersymmetric squashing implies that the corresponding integrated correlators truncate at order $\mu^0$. All contributions at each inverse power of $\mu$ must therefore cancel upon integration.

Section~\ref{sec:bulk} presents the bulk calculation of $c_T$ in the two ensembles. Section~\ref{sec:general} extends the analysis to higher point functions and discusses cluster decomposition and the flat-space limit. We conclude in Section~\ref{sec:discussion}. Appendix~\ref{app:metric-vertices} contains the quadratic fluctuation action.

\section{The bulk calculation}
\label{sec:bulk}

We start with calculating the tree-level TT two-point function and its one-loop and two-loop differences between ensembles. The quadratic action fixes the tree level contribution and the contraction of the global holonomy mode. The coupling between the holonomy mode and two external TT sources, together with its cubic self-interaction, determine the leading ensemble difference. 

\subsection{The supergravity action}

To make the choice of bulk ensemble explicit, we start in eleven dimensions from the bosonic two-derivative action of Euclidean eleven-dimensional supergravity in first-order form. The fields are the metric $g$, a three-form gauge potential $A_3$ and an auxiliary seven-form $H_7$
\begin{equation}
 I_{11}[g,A_3,H_7] = \frac{1}{2\kappa_{11}^2}\int_{M_{11}}\!\left[ -R \star 1 + \frac12 H_7\wedge\star_{}H_7 + \rmi\,\dd A_3\wedge H_7+\frac{\rmi}{6}A_3\wedge \dd A_3\wedge \dd A_3 \right]+I_{\partial}\,.
 \label{eq:parent-action}
\end{equation}
The boundary action $I_{\partial}$ includes the GHY term for a fixed induced metric and counterterms needed to cancel power-law divergences.

The algebraic equation of motion for $H_7$ gives $H_7=-\rmi\star \dd A_3$. Eliminating $H_7$ gives the usual three-form action
\begin{equation}
 I_{11}[g,A_3] = \frac1{2\kappa_{11}^2}\int_{M_{11}}\left(-R_{}\star_{} 1 + \frac12\dd A_3\wedge\star_{}\dd A_3 + \frac{\rmi}{6} A_3\wedge \dd A_3\wedge \dd A_3\right) + I_{\partial}\,,
 \label{eq:eleven-dimensional-action}
\end{equation}
with $A_3$ fixed on the boundary. The on-shell variation with respect to $A_3$ is\footnote{The conjugate momentum does not correspond to the Page charge, for which an improvement is needed due to the CS term \cite{Moore:2004jv}.}
\begin{equation}
	\delta_{A_3} I_{11}[g,A_3] = \frac{1}{2\kappa_{11}^2}\int_{\partial M_{11}} \delta A_3 \wedge
	\left(\star \dd A_3 + \frac{\rmi}{3} A_3 \wedge \dd A_3\right)\,.
	\label{eq:variational leftover}
\end{equation}
In the truncation considered below, the three-form has only external components and the Chern--Simons contribution vanishes. The momentum conjugate to the boundary value of $A_3$ then reduces to $\star\dd A_3=\rmi H_7$, where we used the algebraic equation of motion for $H_7$.

Alternatively, we can integrate out $A_3$ first. Integrating the mixed term in~\eqref{eq:parent-action} by parts gives
\begin{equation}
 \rmi\int_{M_{11}}\dd A_3\wedge H_7
 =\rmi\int_{M_{11}} A_3\wedge\dd H_7
 +\rmi\int_{\partial M_{11}} A_3\wedge H_7\,.
\end{equation}
In general the Chern--Simons coupling makes the functional integral over $A_3$ non-Gaussian. In our truncation, integrating over the bulk modes of $A_3$ imposes $\dd H_7=0$. The boundary term provides the canonical pairing between $A_3$ and $H_7$, and determines the kernel of the integral transform relating the fixed holonomy and fixed flux ensembles. Integrating $A_3$, including its boundary value, with this kernel gives the partition function at fixed seven-form flux.

The classical two-derivative bulk equations of motion, coming from \eqref{eq:eleven-dimensional-action} possess a global scaling symmetry~\cite{Cremmer:1997xj}. It generates a one-parameter family of background solutions and a spacetime-constant collective mode, whose value the local equations leave unfixed before boundary conditions are specified. On the $\mathrm{AdS}_4$ backgrounds considered here, we parameterize this collective mode by the change in the three-form holonomy, $\delta\mu\equiv\mu-\mu_0$, relative to a reference background with holonomy $\mu_0$. We also refer to this collective degree of freedom as the holonomy mode. The transformations preserving the solutions are
\begin{equation}
 g^{(11)}_{MN}=\left(1+\frac{\delta\mu}{\mu_0}\right)^{2/3}
                   \widehat g^{(11)}_{MN}\,,\qquad
 A_3=\left(1+\frac{\delta\mu}{\mu_0}\right)\widehat A_3\,,\qquad
 \partial_M\delta\mu=0\,.
 \label{eq:eleven-dimensional-scaling}
\end{equation}
To encode the holonomy variation entirely in $\delta\mu$, we fix the reference holonomy of the hatted three-form:
\begin{equation}
\mu_0 =- \frac{2\pi \rmi }{(2\pi\ell_p)^3} \int_{S^3_{\partial}}\widehat A_3\,,\qquad
 \mu  =- \frac{2\pi \rmi}{(2\pi\lp)^3} \int_{S^3_{\partial}} A_3  = \mu_0+\delta\mu\,,
 \label{eq:reference-period}
\end{equation}
where the boundary integrals need to be supersymmetrically renormalized. 

Every term in the bulk action, including the Chern-Simons term, acquires the same overall factor and the dependence on $\delta \mu$ can be extracted in front
\begin{equation}
 I_{11,\mathrm{bulk}}[g_{11},A_3] = \left(1+\frac{\delta\mu}{\mu_0}\right)^3 I_{11,\mathrm{bulk}}[\widehat g_{11},\widehat A_3]\,.
 \label{eq:eleven-dimensional-homogeneity}
\end{equation}
Thus, if the hatted fields solve the bulk equations, the transformed fields also solve them for any constant $\delta\mu$ with $1+\delta\mu/\mu_0>0$, and the transformation preserves the family of background solutions while changing the holonomy, flux, and radius. Boundary conditions determine whether the holonomy is held fixed or integrated over.

We compactify on $Y_7=S^7/\mathbb Z_k$ with a reference metric $\dd s_7^2$ of radius $2L$. We truncate the four-dimensional theory to four-dimensional metric, the breathing mode $u(x)$ and the external three-form $C_3(x)$ \cite{Bremer:1998zp}. This bosonic truncation is non-supersymmetric, but that is not of essence for our calculation. We take
\begin{equation}
 \dd s_{11}^2=e^{-7u(x)}\dd s_4^2+e^{2u(x)}\dd s_7^2\,,\qquad A_3=C_3(x)\,,\qquad G_4=F_4=\dd C_3\,.
 \label{eq:truncation-ansatz}
\end{equation}
The internal volume fixes the four-dimensional gravitational coupling in terms of the eleven-dimensional one $\kappa_4^2=\kappa_{11}^2/\vol(Y_7)$, giving
\begin{equation}
 \vol(S^7/\mathbb Z_k)=\frac{\pi^4(2L)^7}{3k}\,,\qquad
 \kappa_4^2=\frac{3\pi^4k\lp^9}{L^7}\,.
 \label{eq:Newton}
\end{equation}
Integrating~\eqref{eq:eleven-dimensional-action} over $Y_7$ gives the four-dimensional action
\begin{equation}
 I_4=\frac1{2\kappa_4^2}\int\!\sqrt g\left[
 -R+\frac{63}{2}(\partial u)^2-\frac{21}{2L^2}e^{-9u}
             +\frac{e^{21u}}{2\cdot4!}F_4^2\right]+I_{\partial,4}\,,
 \label{eq:reducedaction}
\end{equation}
with fixed boundary holonomy. The boundary action $I_{\partial,4}$ contains the GHY term and counterterms. The three-form equation of motion and the Legendre term that changes the boundary condition to fixed flux are
\begin{equation}
 e^{21u}*_4 F_4=iq\,,\qquad I_{\mathrm{Leg}}=-\frac1{2\kappa_4^2}\int_{\partial} C_3\,e^{21u}*_4F_4\,,
 \label{eq:topform-flux}
\end{equation}
where $q$ is an integration constant. The external three-form has no local propagating polarization, but its boundary holonomy and electric flux remain a conjugate pair. It is important to keep track of this non-dynamical field strength in four dimensions since it contributes to the effective cosmological constant and alters observables 1-loop order, as already discussed in early work on three-form gauge fields coupled to gravity \cite{Duff:1980qv,Aurilia:1980xj,Hawking:1984hk} (see also \cite{Dabholkar:2014wpa} for a discussion on this non-dynamical $C_3$ mode in the context of AdS$_4$ holography). In particular we note that the importance of keeping $C_3$ was emphasised in \cite{Duff:1980qv} where the authors showed that the three-form and its ghost tower have a non-trivial one-loop Euler counterterm and trace anomaly despite having no local propagating modes. This fact has direct consequences for precision holography beyond the classical order \cite{Bobev:2026gir}.

\subsection{Expanding the action}
\label{sec:offshell-vertices}
\label{sec:offshell-collective}

The coefficient $c_T$ is quadratic in a boundary transverse traceless (TT) fluctuations. At tree level only the TT fluctuations contribute, but at one loop we will be interested to determine the vertices between the collective mode $\delta \mu$ and the TT metric fluctuations, which will ultimately explain the difference in the evaluation of $c_T$ in the two different ensembles.

We start with expanding~\eqref{eq:reducedaction}, without imposing the three-form equation or fixing its electric integration constant, around the background $\bar R_{\mu\nu}=-3\bar g_{\mu\nu}/L^2$, $\bar u=0$ and $\bar F_4=3i\,\vol_{\bar g}/L$. We fix the four-dimensional diffeomorphisms by requiring the traceless metric fluctuation to be transverse
\begin{equation}
 F_\mu[h]\equiv\bar\nabla^\nu h_{\mu\nu} - \frac14\bar\nabla_\mu\tau=0\,.
\end{equation}
This removes the longitudinal vector and scalar, leaving
\begin{equation}
 \begin{aligned}
 g_{\mu\nu}&=\bar g_{\mu\nu}+h_{\mu\nu}\,,\qquad
 h_{\mu\nu}=h_{\mu\nu}^{\mathrm{TT}}+\frac14\bar g_{\mu\nu}\tau\,,\\
 \bar\nabla^\mu h_{\mu\nu}^{\mathrm{TT}}&=0\,,\qquad \hspace{0.75cm}
 \bar g^{\mu\nu}h_{\mu\nu}^{\mathrm{TT}}=0\,,\\
 C_3&=\bar C_3+c_3\,,\qquad \hspace{0.25cm}
 \dd c_3=\frac{3i}{L}f\,\vol_{\bar g}\,.
 \end{aligned}
 \label{eq:raw-fluctuations}
\end{equation}
The dimensionless $f$ denotes the derivative of $c_3$ in~\eqref{eq:raw-fluctuations}. The complete expansion through quadratic order in the local fields $(h^{\mathrm{TT}},\tau,u,f)$ is given in Appendix~\ref{app:metric-vertices}. For the leading ensemble difference we keep the collective holonomy mode $\delta\mu$ introduced in~\eqref{eq:eleven-dimensional-scaling}, together with the external TT fluctuations. We separate this collective mode from the local fluctuations using~\eqref{eq:truncation-ansatz}, while keeping the reference $L$ and $\kappa_4$ fixed, such that
\begin{equation}
 \begin{aligned}
 g_{\mu\nu}&=\left(1+\frac{\delta\mu}{\mu_0}\right)^3\widehat g_{\mu\nu}\,,\qquad
 C_3=\left(1+\frac{\delta\mu}{\mu_0}\right)\widehat C_3\,,\qquad u=\widehat u+\frac13\log\!\left(1+\frac{\delta\mu}{\mu_0}\right)\,.
 \end{aligned}
 \label{eq:offshell-scale-chart}
\end{equation}
Since $\delta\mu$ is spacetime constant, substituting~\eqref{eq:offshell-scale-chart} into the action factors out its entire bulk dependence, as in~\eqref{eq:eleven-dimensional-homogeneity}:
\begin{equation}
 I_{4,\mathrm{bulk}}[g,u,C_3]
       =\left(1+\frac{\delta\mu}{\mu_0}\right)^3
         I_{4,\mathrm{bulk}}[\widehat g,\widehat u,\widehat C_3]\,.
 \label{eq:offshell-homogeneity}
\end{equation}
This holds for arbitrary configurations of the hatted fields. The boundary terms, including the counterterms, preserve the same rescaling property. Expanding the hatted fields as in~\eqref{eq:raw-fluctuations}, the full two-derivative action takes the form
\begin{equation}
 I_4=\left(1+\frac{\delta\mu}{\mu_0}\right)^3
       \bigl(I_0+Q_1+Q_2+Q_3+\cdots\bigr)\,.
 \label{eq:offshell-Q-expansion}
\end{equation}
Here $I_0$ is the renormalized background action at $\mu_0$, and $Q_n$ is homogeneous of degree $n$ in the hatted fluctuations, including the boundary terms. The first variation $Q_1$ is a boundary functional and need not vanish. For the $c_T$ calculation, the hatted form has fixed reference holonomy, the breathing scalar has zero source, and the metric source is TT on the round background. The completed first variation then vanishes, $Q_1=0$.

The terms needed for the tree level calculation of $c_T$ and the leading loops involving $\delta \mu$ are
\begin{equation}
 \begin{aligned}
 I_4^{(c_T)}={}&I_0+\frac{3I_0}{\mu_0}\delta\mu
       +\frac{3I_0}{\mu_0^2}(\delta\mu)^2+Q_{2,\mathrm{TT}} + \frac{3\delta\mu}{\mu_0}Q_{2,\mathrm{TT}}
       +\frac{3(\delta\mu)^2}{\mu_0^2}Q_{2,\mathrm{TT}}
       +\frac{I_0}{\mu_0^3}(\delta\mu)^3\,.
 \end{aligned}
 \label{eq:ct-relevant-action}
\end{equation}
As shown in Appendix~\ref{app:metric-vertices}, the TT fluctuation has no quadratic mixing with the local trace, breathing mode or three-form. We can therefore set $\widehat\tau=\widehat u=\widehat f=0$ in~\eqref{eq:raw-quadratic} for the external gravitons while retaining the collective variation~\eqref{eq:offshell-scale-chart}. Writing $\widehat h_{\mu\nu}=\widehat h_{\mu\nu}^{\mathrm{TT}}$ and $\widehat h^2=\widehat h_{\mu\nu}\widehat h^{\mu\nu}$ gives
\begin{equation}
 \begin{aligned}
 Q_{2,\mathrm{TT}}={}&\frac1{2\kappa_4^2}\int\vol_{\bar g}\,
 \bigg\{\frac14\bar\nabla_\rho\widehat h_{\mu\nu}
                   \bar\nabla^\rho\widehat h^{\mu\nu}
       -\frac1{2L^2}\widehat h^2 + \frac12\bar\nabla_\rho\left[
       \widehat h^{\mu\nu}\bar\nabla_\mu\widehat h^\rho{}_{\nu}
       -\bar\nabla^\rho\widehat h^2\right]\bigg\}
       +I_{\partial,4,\mathrm{TT}}^{(2)}\,.
 \end{aligned}
 \label{eq:offshell-TT-block}
\end{equation}
All contractions and covariant derivatives use $\bar g$, and $I_{\partial,4,\mathrm{TT}}^{(2)}$ denotes the quadratic TT part of the original boundary action. The $Q_{2,\mathrm{TT}}$ determines the tree-level contribution to $c_T$. The $(\delta \mu)^3$ vertex and the $\delta\mu Q_{2,\mathrm{TT}}$ vertex combined give rise to a tadpole diagram, and the $(\delta\mu)^2Q_{2,\mathrm{TT}}$ vertex gives rise to a seagull diagram, as shown in figure \ref{fig:collective}. 

The quadratic collective term $(\delta \mu)^2$ in~\eqref{eq:ct-relevant-action} determines the propagator of the collective holonomy mode $\delta\mu$. At fixed holonomy $\delta\mu=0$. At fixed flux the boundary Legendre term cancels the linear term at the saddle.

\subsection{Tree-level contribution}

We evaluate $Q_{2,\mathrm{TT}}$ in~\eqref{eq:offshell-TT-block} on Euclidean $\mathrm{AdS}_4$ at the reference holonomy $\mu_0$. In Fefferman--Graham coordinates we expand the dimensionless TT perturbation as $(z^2/L^2)\widehat h_{ij}(z,p)$ with boundary value $h^{(0)}_{ij}(p)$. For a boundary mode of magnitude $p=|\boldsymbol p|$, we write the perturbation as $h^{(0)}_{ij}(p)f_p(z)$. The linearized AdS Einstein equation reduces to the massless-scalar radial equation in the first line below. Unit boundary value and regularity as $z\to\infty$ select its bulk-to-boundary solution~\cite{Mueck:1998ug,Chowdhury:2012km}. Substitution into the Euclidean quadratic action, including the Gibbons--Hawking term and local counterterms~\cite{deHaro:2000vlm}, gives the second line up to local terms,
\begin{equation}
 \begin{aligned}
 f_p''-\frac{2}{z}f_p'-p^2f_p
   &=0\,,\qquad f_p(0)=1\,,\qquad f_p(z)=(1+pz)\rme^{-pz}\,,\\
 Q_{2,\mathrm{TT}}^{\mathrm{ren}}[h^{(0)}]
   &=-\frac{L^2}{8\kappa_4^2}
       \int\!\frac{\dd^3p}{(2\pi)^3}\,p^3
             h_{ij}^{(0)}(p)\Pi_{ij,kl}(p)h_{kl}^{(0)}(-p)\,,
 \end{aligned}
 \label{eq:treeaction}
\end{equation}
where $\Pi_{ij,kl}=\tfrac12(P_{ik}P_{jl}+P_{il}P_{jk}-P_{ij}P_{kl})$ and $P_{ij}=\delta_{ij}-p_ip_j/p^2$.

The connected two-point function of the stress-tensor is found by taking two variations of \eqref{eq:treeaction} with respect to the metric fluctuation~\cite{DHoker:2002nbb}. With the normalization $\delta S=\tfrac12\int h_{ij}^{(0)}T^{ij}$, this equals
\begin{equation}
 \begin{aligned}
 \langle T_{ij}(\boldsymbol p)T_{kl}(\boldsymbol p')\rangle_{\mathrm{tree},\mu_0}
   &=-4\left.\frac{\delta^2 Q_{2,\mathrm{TT}}^{\mathrm{ren}}}
       {\delta h_{ij}^{(0)}(-\boldsymbol p)\,\delta h_{kl}^{(0)}(-\boldsymbol p')}\right|_{h^{(0)}=0}\\
   &=(2\pi)^3\delta^{(3)}(\boldsymbol p+\boldsymbol p')\,
       \frac{L^2}{\kappa_4^2}p^3\Pi_{ij,kl}(\boldsymbol p)\,.
 \end{aligned}
 \label{eq:tree-TT-correlator}
\end{equation}
We suppress the overall momentum delta function in subsequent correlators. In the normalization of \cite{Chester:2018aca}, with $c_T = 1$ for a free real scalar, the Fourier transform of the position-space stress-tensor two-point function equals
\begin{equation}
	\langle T_{ij}(\boldsymbol p)T_{kl}(-\boldsymbol p)\rangle = \frac{c_T}{256} p^3 \Pi_{ij,kl}(\boldsymbol p)\,.
\end{equation}
Reading off this coefficient from~\eqref{eq:tree-TT-correlator} and using~\eqref{eq:Newton} gives
\begin{equation}
 \cT^{(0)}(\mu_0)=\frac{256L^2}{\kappa_4^2}
          =\frac{256}{3\pi^4k}\left(\frac L\lp\right)^9 = \frac{256}{3\pi^4k} \mu_0^3\,.
 \label{eq:treecT}
\end{equation}

\subsection{Contributions from the collective mode}
\label{sec:reduced-collective}

\begin{figure}[t]
 \centering
 \begin{tikzpicture}
  \foreach \offset/\topology/\term [count=\panel] in {
    0/tree/{Q_{2,\mathrm{TT}}^{\mathrm{ren}}},
    5.2/seagull/{\delta Q_{\mathrm{sg}}^{\mathrm{ren}}},
    10.4/tadpole/{\delta Q_{\mathrm{tad}}^{\mathrm{ren}}}}{
   \begin{scope}[xshift=\offset cm]
    \draw[AdS boundary] (0,1.45) ++(-140:2.65) arc (-140:-40:2.65);
    \foreach \angle/\index in {-124/1,-56/2}{
     \path (0,1.45) ++(\angle:2.65) coordinate (source\index);
     \fill (source\index) circle (1.6pt) node[below=5pt,font=\small] {$h^{(0)}(x_{\index})$};
    }
    \ifnum\panel=1
     \draw[source leg] (source1) .. controls (-1.05,.45) and (1.05,.45) .. (source2);
    \else
     \draw[source leg] (source1) -- (0,0);
     \draw[source leg] (source2) -- (0,0);
     \pic {\topology};
    \fi
    \node at (0,-1.60) {$\term$};
   \end{scope}
  }
 \end{tikzpicture}
\caption{The tree-level graviton diagram (left), seagull (center) and tadpole (right) give the three terms in~\eqref{eq:collective-wick-expansion}. Wavy lines denote gravitons sourced at the boundary points $x_1,x_2$. Dashed lines contract the global holonomy mode with $D_{\delta\mu}=-1/\chi$, and $j_3$ is its cubic coupling. The source vertices include the bulk integrals and boundary terms. Metric differentiation gives the tree-level two-point function~\eqref{eq:tree-TT-correlator} and the loop corrections~\eqref{eq:collective-TT-correlators}.}
 \label{fig:collective}
\end{figure}
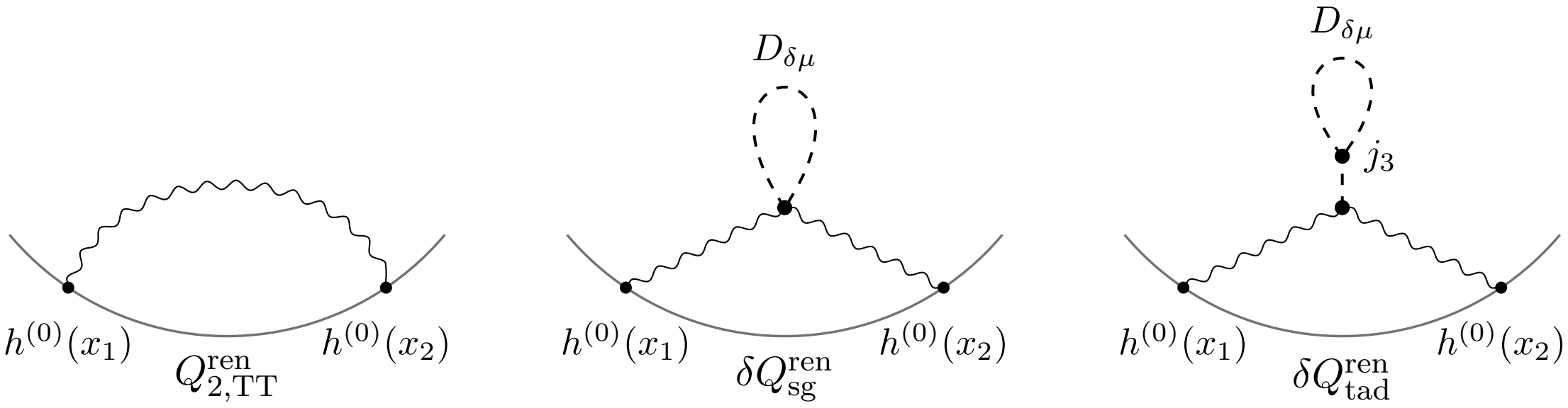

Fixing the electric flux $N$ leaves its conjugate variable, the boundary three-form holonomy $\mu=\mu_0+\delta\mu$, to be integrated over in the bulk path integral, with the additional Legendre term in~\eqref{eq:topform-flux} adding $N(\mu_0+\delta\mu)$. At two-derivative order we set $\mathcal B_0=0$ in~\eqref{eq:intro-corrected N}. Then $N=\mathcal C_0\mu_0^2$ and the linear term cancels the one in~\eqref{eq:ct-relevant-action}. Putting the local bulk fields on shell leaves the collective-mode action $I_{N,\mathrm{coll}}$. At zero source, using $I_0=-\mathcal C_0\mu_0^3/3$ from~\eqref{eq:intro-tree} gives
\begin{equation}
 \begin{aligned}
 I_{N,\mathrm{coll}}(\delta\mu)=-2I_0-\frac\chi2(\delta\mu)^2
                  -\frac{j_3}{6}(\delta\mu)^3\,, \qquad \chi = 2\mathcal C_0\mu_0\,,\qquad j_3 = 2\mathcal C_0=\frac{4}{\pi^2 k}\,.
 \end{aligned}
 \label{eq:collectiveaction}
\end{equation}
We take the contour $C_\mu$ for $\delta\mu$ along the imaginary axis through the saddle $\mu_0$, writing $\mu=\mu_0+\rmi y$ with $y\in\mathbb R$. Thus $\delta\mu=\rmi y$, giving the Gaussian weight $\exp(-\chi y^2/2)$ and the collective propagator
\begin{equation}
 D\equiv D_{\delta\mu} = \langle(\delta\mu)^2\rangle_0
 =-\frac1\chi=-\frac{\pi^2 k}{4\mu_0}\,.
 \label{eq:collectivepropagator}
\end{equation}
Substituting the on-shell TT contribution~\eqref{eq:treeaction} into~\eqref{eq:offshell-Q-expansion} gives the collective-mode action through quadratic order in the boundary source,
\begin{equation}
 I_{N,\mathrm{coll}}[\delta\mu,h^{(0)}]
 =I_{N,\mathrm{coll}}(\delta\mu)
 +\left(1+\frac{\delta\mu}{\mu_0}\right)^3
 Q_{2,\mathrm{TT}}^{\mathrm{ren}}[h^{(0)}]
 +O\!\left((h^{(0)})^3\right)\,.
 \label{eq:collective-source-action}
\end{equation}
The quadratic term in the negative logarithm of this integral gives the collective contribution to the fixed-flux effective action,
\begin{equation}
 \begin{aligned}
 I_{N,\mathrm{eff}}^{(2)}[h^{(0)}]
 &=\left\langle\left(1+\frac{\delta\mu}{\mu_0}\right)^3\right\rangle_{\mathrm{coll}}
 Q_{2,\mathrm{TT}}^{\mathrm{ren}}[h^{(0)}]\,, \qquad \langle f\rangle_{\mathrm{coll}} = \frac{\int_{C_\mu}\frac{\dd\mu}{2\pi\rmi}\, f(\delta\mu)\,\rme^{-I_{N,\mathrm{coll}}(\delta\mu)}}
             {\int_{C_\mu}\frac{\dd\mu}{2\pi\rmi}\,\rme^{-I_{N,\mathrm{coll}}(\delta\mu)}}\,.
 \end{aligned}
 \label{eq:collective-generating-functional}
\end{equation}
The mixed cubic vertex in~\eqref{eq:collective-source-action} is $(3\delta\mu/\mu_0)Q_{2,\mathrm{TT}}^{\mathrm{ren}}$ and has one holonomy leg and two graviton legs. Its Gaussian average vanishes on its own, since $\langle\delta\mu\rangle_0=0$. Expanding the bulk weight for~\eqref{eq:collectiveaction} supplies the insertion $+j_3(\delta\mu)^3/3!$, which can contract with the mixed vertex. Through one collective loop,~\eqref{eq:collective-generating-functional} therefore gives
\begin{equation}
 \begin{aligned}
 I_{N,\mathrm{eff}}^{(2)}
 &=Q_{2,\mathrm{TT}}^{\mathrm{ren}}
   +\left\langle\frac{3(\delta\mu)^2}{\mu_0^2}\,Q_{2,\mathrm{TT}}^{\mathrm{ren}}\right\rangle_0 + \left\langle\left(\frac{3\delta\mu}{\mu_0}\,Q_{2,\mathrm{TT}}^{\mathrm{ren}}\right)\left(\frac{j_3}{3!}(\delta\mu)^3\right)\right\rangle_0 + \ldots\,.
 \end{aligned}
 \label{eq:collective-wick-expansion}
\end{equation}
The first term here is the tree-level contribution, the second gives a seagull contribution and the third term gives a tadpole contribution, which are all displayed in Figure~\ref{fig:collective}. Evaluating the latter two contributions gives
\begin{equation}
 \begin{aligned}
 \delta Q_{\mathrm{sg}}^{\mathrm{ren}}[h^{(0)}]
 &=\frac{3}{\mu_0^2}\langle(\delta\mu)^2\rangle_0
 Q_{2,\mathrm{TT}}^{\mathrm{ren}}[h^{(0)}]
 =-\frac{3}{\mu_0^2\chi}Q_{2,\mathrm{TT}}^{\mathrm{ren}}[h^{(0)}]\,,\\
 \delta Q_{\mathrm{tad}}^{\mathrm{ren}}[h^{(0)}]
 &=\frac{3}{\mu_0}\frac{j_3}{3!}\langle(\delta\mu)^4\rangle_0
 Q_{2,\mathrm{TT}}^{\mathrm{ren}}[h^{(0)}]
 =\frac{3j_3}{2\mu_0\chi^2}Q_{2,\mathrm{TT}}^{\mathrm{ren}}[h^{(0)}]\,,
 \end{aligned}
 \label{eq:diagrams}
\end{equation}
The mixed vertex can attach to any of the three legs of the cubic vertex. The remaining two legs contract with each other, giving
\begin{equation}
 \langle(\delta\mu)^4\rangle_0
 =3D_{\delta\mu}^2=\frac{3}{\chi^2}\,.
 \label{eq:collective-fourth-moment}
\end{equation}
Substituting~\eqref{eq:treeaction} and~\eqref{eq:collectiveaction} into~\eqref{eq:diagrams}, with $I_0=-2\pi^2L^2/\kappa_4^2$, gives
\begin{equation}
 \begin{aligned}
 \delta Q_{\mathrm{sg}}^{\mathrm{ren}}[h^{(0)}]
 &=\frac{1}{32\pi^2}\int\!\frac{\dd^3p}{(2\pi)^3}\,p^3
 h_{ij}^{(0)}(p)\Pi_{ij,kl}(p)h_{kl}^{(0)}(-p)\,,\\
 \delta Q_{\mathrm{tad}}^{\mathrm{ren}}[h^{(0)}]
 &=-\frac{1}{64\pi^2}\int\!\frac{\dd^3p}{(2\pi)^3}\,p^3
 h_{ij}^{(0)}(p)\Pi_{ij,kl}(p)h_{kl}^{(0)}(-p)\,.
 \end{aligned}
 \label{eq:collective-boundary-actions}
\end{equation}
Taking the same normalisation as in the tree-level calculation \eqref{eq:tree-TT-correlator}, and thus taking $-4$ times the second metric derivative of each quadratic action, gives the seagull and tadpole contributions to the two-point function
\begin{equation}
 \begin{aligned}
 \delta\langle T_{ij}(p)T_{kl}(-p)\rangle_{\mathrm{sg}}
 &=-\frac{1}{4\pi^2}p^3\Pi_{ij,kl}(p)\,,\\
 \delta\langle T_{ij}(p)T_{kl}(-p)\rangle_{\mathrm{tad}}
 &=\frac{1}{8\pi^2}p^3\Pi_{ij,kl}(p)\,.
 \end{aligned}
 \label{eq:collective-TT-correlators}
\end{equation}
Comparing with $(c_T/256)p^3\Pi_{ij,kl}$, in precisely the normalization used in~\eqref{eq:treecT}, we obtain
\begin{equation}
 \delta c_{T,\mathrm{sg}}=-\frac{64}{\pi^2}\,,\qquad
 \delta c_{T,\mathrm{tad}}=\frac{32}{\pi^2}\,,\qquad
 \Delta c_{T,\mathrm{coll}}^{(1)}=-\frac{32}{\pi^2}\,.
 \label{eq:bulkanswer}
\end{equation}
The two-derivative action~\eqref{eq:offshell-Q-expansion} also fixes the vertices for further holonomy loops. The first subleading correction to the tadpole requires the quadratic graviton vertex at eight derivatives in eleven dimensions. 

\paragraph{Bulk corrections to the graviton vertex.}
To compute the subleading differences, beyond~\eqref{eq:bulkanswer}, we need to determine the correction to the vertex with two gravitons and one holonomy leg. To do so we use the four-derivative action of four-dimensional minimal $\mathcal N=2$ gauged supergravity \cite{Bobev:2021oku}. The local fluctuations of $u$ and $C_3$ decouple from the external TT mode in~\eqref{eq:offshell-TT-block}, and we set the graviphoton in the four-dimensional $\mathcal N=2$ theory to zero. The only relevant terms we keep are the  curvature-squared contributions $(c_1-c_2)C_{abcd}C^{abcd}+c_2 E_4$.

We use the four-dimensional couplings obtained by matching to boundary observables~\cite{Bobev:2021oku,Bobev:2026gir,Bobev:2022eus}. Through order $\mu=(L/\lp)^3$ we have
\begin{equation}
 32\pi^2c_1=-\frac{\mu}{k}\,,\qquad
 32\pi^2c_2=-\frac{\mu}{3k}\,,\qquad
 \frac{\pi L^2}{2G_{\rm N}}=\frac{2\mathcal C_0}{3}\mu^3+\frac{1}{3k}\mu\,.
 \label{eq:four-derivative-couplings}
\end{equation}
The renormalization of the four-dimensional gravitational coupling gave it a linear term in $\mu$, which adjusts the cubic interaction between one holonomy mode and two TT perturbations, but not the quartic interaction between two holonomy modes and two TT fluctuations. Expanding the Einstein and Weyl-squared terms to quadratic order in the metric fluctuation $h$, we need to evaluate the following contributions 
\begin{equation}
 \begin{aligned}
 U_2[h]&=\frac{2G_{\rm N}}{\pi L^2}I_{\rm EH}^{(hh)}[\mu,h]
       =\frac{3}{2\mathcal C_0\mu_0^3}Q_{2,\mathrm{TT}}[h]\,,\\
 \mathcal W_2[h]&=\frac{1}{32\pi^2}\int_M\vol_{\bar g}\,
   C^{(1)}_{abcd}[h]C^{(1)\,abcd}[h]\,.
 \end{aligned}
 \label{eq:8der-corrections-functionals}
\end{equation}
The Euler integral has vanishing metric variation, and does not contribute. Through order $(L/\ell_p)^3$ the quadratic TT action is
\begin{equation}
 \begin{aligned}
 I^{(hh)}[\mu,h]&=\frac{2\mathcal C_0}{3}\mu^3 U_2[h]+Q_8[\mu,h]\,,\\
 Q_8[\mu,h]&=\frac{\mu}{3k}U_2[h]
   +32\pi^2\bigl(c_1 - c_2 \bigr)\mathcal W_2[h] = \frac{\mu}{3k}\bigl(U_2[h]-2\mathcal W_2[h]\bigr)\,,
 \end{aligned}
 \label{eq:eight-derivative-offshell-TT}
\end{equation}
where we used~\eqref{eq:four-derivative-couplings}. To evaluate $Q_8$ on external gravitons we use the local Einstein equations, which tell us that
\begin{equation}
 R_{ab}=-\frac{3}{L^2}g_{ab}\,,\qquad E_4=C_{abcd}C^{abcd}-2R_{ab}R^{ab}+\frac23 R^2 = C_{abcd}C^{abcd}+\frac{24}{L^4}\,,
\end{equation}
and subsequently
\begin{equation}
\begin{aligned}
	\chi(M) &= \frac{1}{32 \pi^2}\int_M \vol_{g} \,C_{abcd}C^{abcd} + \frac{3}{4 \pi^2 L^4}\vol_{\rm ren}[g]\\
	& = \frac{1}{32 \pi^2}\int_M \vol_{g} \,C_{abcd}C^{abcd} + \frac{2G_{\rm N}}{\pi L^2}I_{\rm EH}^{\rm ren}[g] \,.	
\end{aligned}
\end{equation}
We now expand the right hand side into metric perturbations $g = \bar g + \epsilon h + \ldots$, while keeping the left hand side $\chi(M) = 1$ for the ball topology. Since the Weyl tensor on round AdS$_4$ vanishes we need to expand the Weyl tensors in the first term to first order. Explicitly we have
\begin{equation}
	\frac{1}{32 \pi^2}\int_M \vol_{g} \,C_{abcd}C^{abcd} = \epsilon^2 \mathcal W_2[h] + \mathcal O(\epsilon^3)\,,\qquad \frac{2G_{\rm N}}{\pi L^2}I_{\rm EH}^{\rm ren}[g] = 1 + \epsilon^2 U_2[h] + \mathcal O(\epsilon^3)\,,
\end{equation}
and thus conclude that $\mathcal W_2[h]=-U_2[h]$ for external gravitons. Substituting this relation into~\eqref{eq:eight-derivative-offshell-TT} and using the normalization in~\eqref{eq:8der-corrections-functionals} with $\mathcal C_0=2/(\pi^2k)$, we find
\begin{equation}
 \begin{aligned}
 Q_8[\mu,h]
 &=\frac{\mu}{k}U_2[h] = \frac{3\pi^2\mu}{4\mu_0^3}\,
 Q_{2,\mathrm{TT}}^{\mathrm{ren}}[h^{(0)}]\,.
 \end{aligned}
 \label{eq:eight-derivative-TT-onshell}
\end{equation}
Expanding the TT action in powers of $\delta\mu$ gives the following vertices through order $(L/\ell_p)^3$,
\begin{equation}
 \begin{aligned}
 I^{(hh)}[\mu_0+\delta\mu,h]
 &=\left[\left(1+\frac{\delta\mu}{\mu_0}\right)^3
   +\frac{3\pi^2}{4\mu_0^2}\left(1+\frac{\delta\mu}{\mu_0}\right)\right]
   Q_{2,\mathrm{TT}}^{\mathrm{ren}}[h^{(0)}]\\
 &=\left[1+\frac{3\pi^2}{4\mu_0^2}
   +\frac{3\delta\mu}{\mu_0}\left(1+\frac{\pi^2}{4\mu_0^2}\right)
   +\frac{3(\delta\mu)^2}{\mu_0^2}
   +\frac{(\delta\mu)^3}{\mu_0^3}\right]
   Q_{2,\mathrm{TT}}^{\mathrm{ren}}[h^{(0)}]\,.
 \end{aligned}
 \label{eq:tt-action-vertices}
\end{equation}

\paragraph{Fixed holonomy and fixed flux.}
Evaluating $Q_{2,\mathrm{TT}}^{\mathrm{ren}}$ as in~\eqref{eq:tree-TT-correlator} gives the following two-graviton vertices in the normalization of $c_T$,
\begin{equation}
 \begin{aligned}
 c_T^{\rm vert}(\mu_0+\delta\mu) &= \frac{256\mu_0^3}{3\pi^4 k}+\frac{64\mu_0}{\pi^2 k} + \left(\frac{256\mu_0^2}{\pi^4 k}+\frac{64}{\pi^2 k}\right)\delta\mu\\ 
 &\quad +\frac{256\mu_0}{\pi^4 k}(\delta\mu)^2
   +\frac{256}{3\pi^4 k}(\delta\mu)^3\,.
 \end{aligned}
 \label{eq:ct-holonomy-expansion}
\end{equation}
At fixed holonomy we set $\delta\mu=0$ in~\eqref{eq:ct-holonomy-expansion}. Only the vertex with no holonomy legs survives, with a relative eight-derivative correction of $3\pi^2/(4\mu_0^2)$. Denoting the holonomy-independent contribution by $g_0$, we have
\begin{equation}
 \langle c_T\rangle_{\mu_0}^{\rm pert}
 =c_T^{\rm vert}(\mu_0)+g_0
 =\frac{256}{3\pi^4 k}\mu_0^3+\frac{64}{\pi^2 k}\mu_0+g_0\,.
 \label{eq:tt-vertex-fixed-holonomy}
\end{equation}
At fixed flux $N$ we instead integrate over $\delta\mu$ and add the Legendre term $N\mu$ to the action. Denoting the mean rank at $\mu_0$ by $\bar N=\left.\partial_\mu J_\mu[0]\right|_{\mu_0}$ as in~\eqref{eq:intro-corrected N}, we obtain through eight derivatives
\begin{equation}
 \begin{aligned}
 I_{N,\mathrm{coll}}(\delta\mu)
 &=\left( 1 + \frac{\delta\mu}{\mu_0} \right)^3 I_0^{(2\partial)}+\left( 1 + \frac{\delta\mu}{\mu_0} \right) I_0^{(8\partial)}+N\mu\\
 &=I_{N,\mathrm{coll}}(0)
   +(N-\bar N)\,\delta\mu
   -\frac{\chi}{2}(\delta\mu)^2-\frac{j_3}{3!}(\delta\mu)^3\,,\\
 I_{N,\mathrm{coll}}(0)
 &=I_0^{(2\partial)}+I_0^{(8\partial)}+N\mu_0 = -\frac{\mathcal C_0}{3}\mu_0^3-\mathcal B_0\mu_0
   +\left(\mathcal C_0\mu_0^2+\mathcal B_0\right)\mu_0 = \frac{2(N-\mathcal B_0)^{3/2}}{3\sqrt{\mathcal C_0}}\,.
 \end{aligned}
 \label{eq:corrected-collective-action}
\end{equation}
where we evaluated the background and flux on the supergravity saddle $N=\bar N=\mathcal C_0\mu_0^2+\mathcal B_0$, the linear term in $\delta\mu$ vanishes and the $\mathcal B_0\mu_0$ contribution to $N\mu_0$ cancels $I_0^{(8\partial)}$. Since the correction is linear in $\mu$, the expressions for $\chi$ and $j_3$ in~\eqref{eq:collectiveaction} still hold at this shifted saddle.

A connected diagram with $r$ holonomy legs on the two-graviton vertex and $s$ cubic holonomy vertices has $(r+3s)/2$ internal lines and hence $(r+s)/2$ loops. At one loop $r+s=2$, giving the seagull and tadpole of~\eqref{eq:bulkanswer}. The eight-derivative correction in~\eqref{eq:ct-holonomy-expansion} leaves the seagull unchanged and adds $64\,\delta\mu/(\pi^2 k)$ to the mixed cubic vertex. The tadpole contraction~\eqref{eq:collective-fourth-moment} gives
\begin{equation}
 \Delta c_{T,8\partial}^{(1)}
 =\frac{64}{\pi^2 k}\left\langle\delta\mu\,
        \frac{j_3}{3!}(\delta\mu)^3\right\rangle_0
 =\frac{32j_3}{\pi^2 k\chi^2}
 =\frac{\pi^2}{4\mu_0^2}\,\delta c_{T,\mathrm{tad}}
 =\frac{8}{\mu_0^2}\,.
 \label{eq:eight-derivative-tadpole}
\end{equation}

\begin{figure}[!htb]
 \centering
 \begin{tikzpicture}[
   font=\small,
   hol/.style={collective line,dash pattern=on 2.1pt off 1.65pt,line cap=round},
   pics/TT pair/.style={code={
     \draw[AdS boundary] (-1.12,-.29) .. controls (-.50,-.76) and (.50,-.76) .. (1.12,-.29);
     \foreach \s in {-1,1}{
       \draw[source leg,decoration={snake,amplitude=.39mm,segment length=2.15mm}]
         (\s*.70,-.518) -- (0,0);
       \fill (\s*.70,-.518) circle (1.4pt);
     }
     \fill (0,0) circle (1.9pt);
   }},
   pics/loop/.style={code={
     \draw[hol] (0,0) .. controls (-.34,.14) and (-.32,.59) .. (0,.59)
                      .. controls (.32,.59) and (.34,.14) .. (0,0);
   }}]
  \foreach \y/\stem/\name/\r in {0/.43/Cubic/1,-3.18/0/Quartic/2}{
   \begin{scope}[yshift=\y cm]
    \node[align=center] at (0,.27) {\name\\[2pt]$V_{\r}$};
    \foreach \x/\weight in {3.15/8,7.15/4,11.15/4}{
     \pic at (\x,0) {TT pair};
     \ifnum\r=1
       \draw[hol] (\x,0) -- (\x,\stem);
       \fill (\x,\stem) circle (1.9pt);
     \fi
     \node at (\x,-.94) {$1/\weight$};
    }
    \begin{scope}[yshift=\stem cm]
     \begin{scope}[xshift=3.15cm]
      \foreach \s in {-1,1}{
       \draw[hol] (0,0) -- (\s*.60,.63);
       \pic[rotate=-\s*45] at (\s*.60,.63) {loop};
       \fill (\s*.60,.63) circle (1.9pt);
      }
     \end{scope}
     \begin{scope}[xshift=7.15cm]
      \draw[hol] (-.70,.83) -- (0,0) -- (.70,.83);
      \foreach \s in {-1,1}{
       \draw[hol] (-.70,.83) .. controls (-.38,.83+\s*.42) and (.38,.83+\s*.42) .. (.70,.83);
       \fill (\s*.70,.83) circle (1.9pt);
      }
     \end{scope}
     \begin{scope}[xshift=11.15cm]
      \foreach \s in {-1,1}{
       \draw[hol] (0,0) .. controls (\s*.52,.06) and (\s*.52,.51) .. (0,.57);
      }
      \draw[hol] (0,.57) -- (0,.91);
      \pic at (0,.91) {loop};
      \foreach \t in {.57,.91}{\fill (0,\t) circle (1.9pt);}
     \end{scope}
    \end{scope}
   \end{scope}
  }
  \begin{scope}[yshift=-6.10cm]
   \node[align=center] at (0,.22) {Quintic\\[2pt]$V_3$};
   \foreach \x/\weight in {5.15/4,9.15/6}{
    \pic at (\x,0) {TT pair};
    \draw[hol] (\x,0) -- (\x,1.08);
    \fill (\x,1.08) circle (1.9pt);
    \node at (\x,-.94) {$1/\weight$};
   }
   \pic[rotate=67] at (5.15,0) {loop};
   \pic[rotate=-113] at (5.15,1.08) {loop};
   \foreach \s in {-1,1}{
    \draw[hol] (9.15,0) .. controls (9.15+\s*.92,0) and (9.15+\s*.92,1.08) .. (9.15,1.08);
   }
  \end{scope}
 \end{tikzpicture}
 \caption{Connected two-loop diagrams for $c_T$ at fixed flux. Wavy lines denote external gravitons. Each diagram in row $r$ contains one mixed vertex $V_r$, $4-r$ cubic holonomy vertices $j_3$ and $6-r$ dashed propagators $D_{\delta\mu}$. The symmetry weight appears below each diagram.}
 \label{fig:two-loop-collective}
\end{figure}
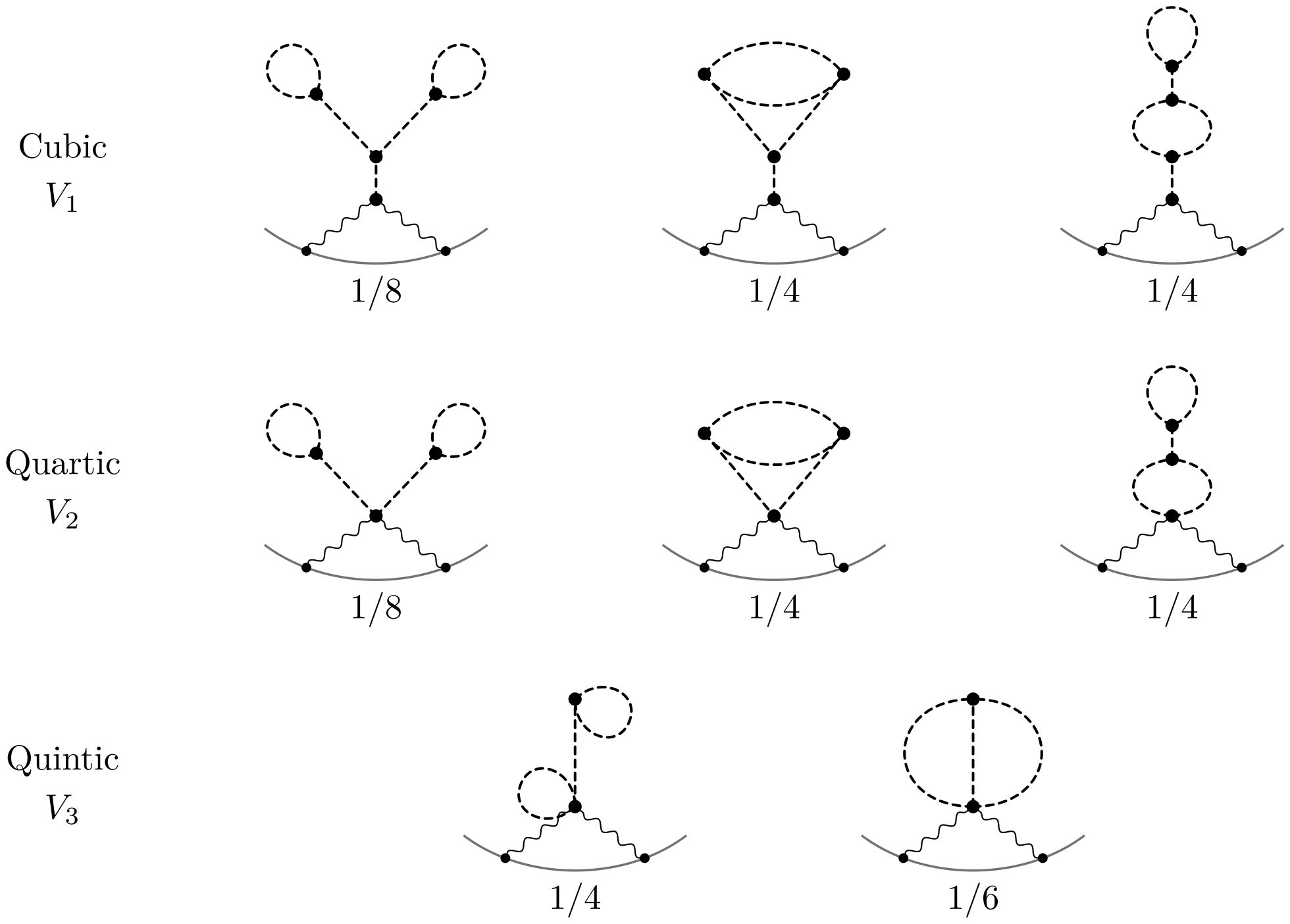

At two loops $r + s=4$, so the mixed cubic, quartic and quintic vertices all contribute, as shown in Figure~\ref{fig:two-loop-collective}. Their two-derivative couplings follow from~\eqref{eq:ct-holonomy-expansion},
\begin{equation}
 V_r=\left.\partial_\mu^r c_T^{(0)}(\mu)\right|_{\mu_0}\,,\qquad
 V_1=\frac{256\mu_0^2}{\pi^4 k}\,,\qquad
 V_2=\frac{512\mu_0}{\pi^4 k}\,,\qquad
 V_3=\frac{512}{\pi^4 k}\,.
 \label{eq:two-loop-vertices}
\end{equation}
Every diagram scales as $V_r D^{6-r}\propto\mu_0^{-3}$. At two loops the eight-derivative correction $64/(\pi^2 k)$ to $V_1$ contributes only at order $\mu_0^{-5}$. Summing the weights in each row gives
\begin{equation}
 \begin{aligned}
 \Delta c_{T,\mathrm{coll}}^{(2)}
 &=\frac58 V_1 j_3^3 D^5+\frac58 V_2 j_3^2 D^4+\frac5{12} V_3 j_3 D^3 = \frac{k}{\mu_0^3}\left(-10+20-\frac{40}{3}\right)
 =-\frac{10k}{3\mu_0^3}\,.
 \end{aligned}
 \label{eq:two-loop-collective}
\end{equation}
The terms with no internal holonomy lines, including $g_0$, cancel in the ensemble difference. For the collective action and vertices retained here, adding the tadpole correction~\eqref{eq:eight-derivative-tadpole} and the two-loop contribution~\eqref{eq:two-loop-collective} to the leading result~\eqref{eq:bulkanswer} gives
\begin{equation}
 \langle c_T\rangle_N^{\rm pert}-\langle c_T\rangle_{\mu_0}^{\rm pert}
 =-\frac{32}{\pi^2}+\frac{8}{\mu_0^2}-\frac{10k}{3\mu_0^3}
 +\mathcal O(\mu_0^{-5})\,.
 \label{eq:bulk-ensemble-difference}
\end{equation}
At the saddle of~\eqref{eq:corrected-collective-action} the flux $N$ equals the round-sphere mean rank $\bar N$ in~\eqref{eq:intro-corrected N}.\footnote{Using $N=\mathcal C_0\mu_0^2$ in~\eqref{eq:intro-ct-exact} would introduce a mismatch by a term $-64\mathcal B_0\mu_0/\pi^2$ at order $(L/\lp)^3$. The leading $(L/\lp)^9$ terms would still cancel.} With this identification the bulk result agrees through order $\mu_0^{-3}$ with the large-$\mu_0$ expansion of the field-theory result~\eqref{eq:intro-ct-exact}.

\section{General sources and \texorpdfstring{$n$}{n}-point functions}
\label{sec:general}

In Section~\ref{sec:bulk} we held the boundary metric fixed while changing the boundary condition on the three-form. We now allow sources $s$ for other bulk fields as well. When the one-point functions vanish, the holonomy mode first contributes to the three-point function at one loop. At four points it contributes already at tree level.

\subsection{Changing the three-form boundary condition}
\label{sec:exact-relations}

The bulk wavefunctional $Z_\mu[s]$ at fixed holonomy and the amplitude $Z_N[s]$ at fixed flux have the same boundary data $s$ for the other fields. With the conventions of~\eqref{eq:intro-potentials}, the connected generating functions are $J_\mu[s]=\log Z_\mu[s]$ and $W_N[s]=\log Z_N[s]=-F_N[s]$. For an insertion $g$ common to both ensembles, its expectation at fixed holonomy is the weighted sum of its fixed-flux expectations. At zero sources,
\begin{equation}
 \avmu{g}=\sum_{N\geq0}p_N(\mu)\,\avN{g}\,,\qquad
 p_N(\mu)=\frac{\rme^{\mu N}Z_N[0]}{Z_\mu[0]}\,.
 \label{eq:rank-average}
\end{equation}
Conversely, projecting the same insertion onto flux $N$ using~\eqref{eq:intro-transform} gives
\begin{equation}
 \avN{g}=\frac{1}{Z_N[0]}\int_{C_\mu}\frac{\dd\mu}{2\pi\rmi}\,
 \rme^{-N\mu}Z_\mu[0]\,\avmu{g}\,.
 \label{eq:holonomy-average}
\end{equation}
As in~\eqref{eq:intro-transform}, we work perturbatively at large $L/\lp$ and neglect the non-perturbative effects of the images $\mu\to\mu+2\pi\rmi n$. Normalizing both partition functions by their values at zero sources gives
\begin{equation}
 J_\mu[s]-J_\mu[0]=\log\bigl\langle\rme^{W_N[s]-W_N[0]}\bigr\rangle_\mu\,,\qquad
 W_N[s]-W_N[0]=\log\bigavN{\rme^{J_\mu[s]-J_\mu[0]}}\,,
 \label{eq:exact-pair}
\end{equation}
where the averages use the zero-source weights in~\eqref{eq:rank-average} and~\eqref{eq:holonomy-average}. We expand $W_N[s]-W_N[0]=\sum_{n\geq1}W_N^{(n)}[s]$ and $J_\mu[s]-J_\mu[0]=\sum_{n\geq1}J_\mu^{(n)}[s]$ in homogeneous powers of $s$. Differentiating the degree-$n$ term once for each insertion and setting $s=0$ gives the connected $n$-point function. If the one-point functions vanish in each flux sector, then $J_\mu^{(1)}=0$ as well. Expanding the fixed-$N$ projection in~\eqref{eq:exact-pair} through fifth order in the sources then gives
\begin{equation}
 \begin{aligned}
 W_N^{(2)}&=\bigavN{J_\mu^{(2)}}\,,\\
 W_N^{(3)}&=\bigavN{J_\mu^{(3)}}\,,\\
 W_N^{(4)}&=\bigavN{J_\mu^{(4)}}+\frac12\left[
 \bigavN{(J_\mu^{(2)})^2}-\bigavN{J_\mu^{(2)}}^2\right]\,,\\
 W_N^{(5)}&=\bigavN{J_\mu^{(5)}}+\bigavN{J_\mu^{(2)}J_\mu^{(3)}}
 -\bigavN{J_\mu^{(2)}}\bigavN{J_\mu^{(3)}}\,.
 \end{aligned}
 \label{eq:gen-cumulants}
\end{equation}

For TT sources the first line of~\eqref{eq:gen-cumulants} relates the two quadratic functionals computed from bulk diagrams in Section~\ref{sec:reduced-collective}. At tree level $J_{\mu_0}^{(2)}=-Q_{2,\mathrm{TT}}^{\mathrm{ren}}$. Taking four times the second metric derivative of $J_\mu^{(2)}$ or $W_N^{(2)}$ gives the stress-tensor two-point function in the corresponding ensemble, as in~\eqref{eq:tree-TT-correlator}. The first nonlinear term in~\eqref{eq:gen-cumulants} is half the variance of the quadratic vertex.

\subsection{The holonomy mode in higher-point functions}
\label{sec:holonomy-diagrams}

\begin{figure}[!htb]
 \centering
 \begin{tikzpicture}[font=\small]
  \foreach \offset/\topology in {0/seagull,3.85/tadpole}{
   \begin{scope}[xshift=\offset cm]
    \draw[AdS boundary] (0,.65) ++(-144:2.1) arc (-144:-36:2.1);
    \foreach \angle in {-127,-90,-53}{
     \path (0,.65) ++(\angle:2.1) coordinate (source);
     \draw[source leg] (source) -- (0,0);
     \fill (source) circle (1.6pt);
    }
    \pic {\topology};
    \node at (0,-2.28) {\topology{} on $J_{\mu_0}^{(3)}$};
   \end{scope}
  }
  \begin{scope}[xshift=9.05cm]
   \draw[AdS boundary] (0,0) circle (1.9);
   \coordinate (leftQ) at (-1.0,0);
   \coordinate (rightQ) at (1.0,0);
   \foreach \angle/\index/\vertex/\side in
     {140/1/leftQ/above left,220/2/leftQ/below left,40/3/rightQ/above right,-40/4/rightQ/below right}{
    \coordinate (source) at (\angle:1.9);
    \draw[source leg] (source) -- (\vertex);
    \fill (source) circle (1.6pt) node[\side] {$x_{\index}$};
   }
   \draw[collective line] (leftQ) -- (rightQ);
   \fill (leftQ) circle (2pt) (rightQ) circle (2pt);
   \node at (0,.88) {$D_{\delta\mu}$};
   \node at (0,-2.28) {holonomy exchange};
  \end{scope}
 \end{tikzpicture}
 \caption{At fixed flux the seagull and tadpole correct the three-graviton vertex at one loop~\eqref{eq:cubic-holonomy}. In the tree-level exchange~\eqref{eq:holonomy-exchange}, a single holonomy line joins two mixed cubic vertices, each carrying two external legs. The right diagram shows one of the three pairings in~\eqref{eq:tree-four-holonomy}.}
 \label{fig:npoint-diagrams}
\end{figure}
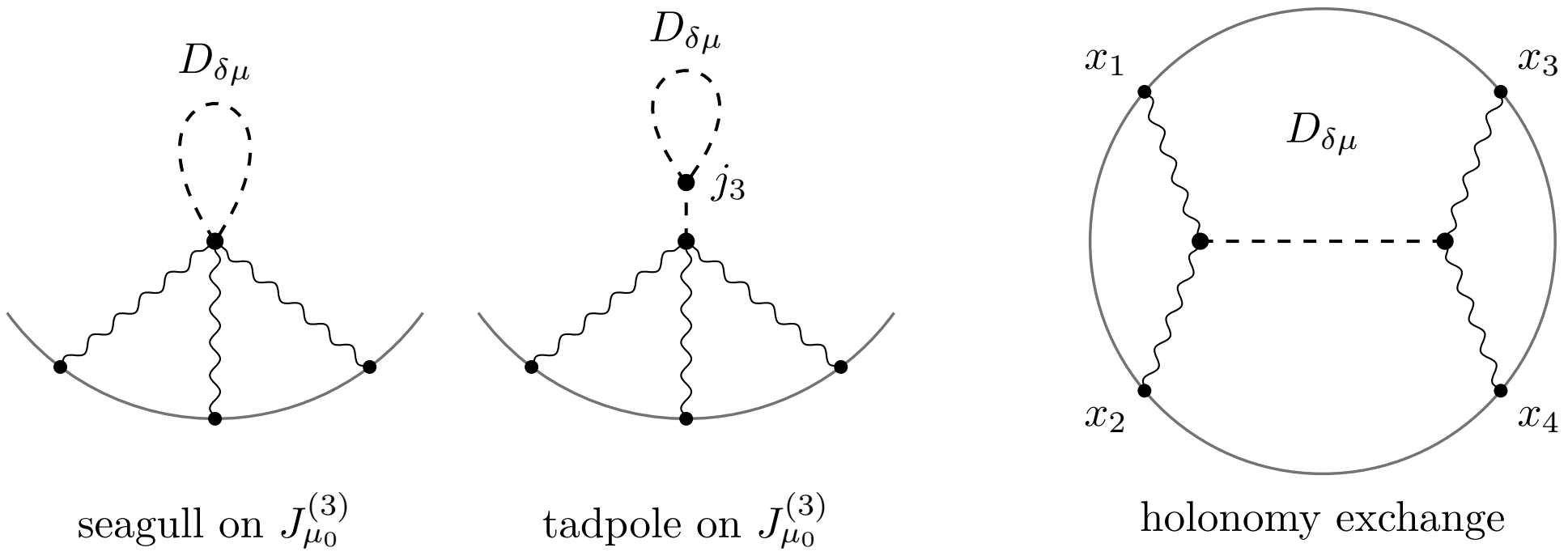

In the integral over $\delta\mu$ each $J_{\mu_0}^{(n)}[s]$ acts as a single vertex with $n$ external legs. For sources invariant under the rescaling~\eqref{eq:eleven-dimensional-scaling}, the two-derivative action~\eqref{eq:offshell-homogeneity} fixes the couplings of these tree-level vertices to the holonomy mode,
\begin{equation}
 J_\mu^{(n)}[s]=\left(1+\frac{\delta\mu}{\mu_0}\right)^3 J_{\mu_0}^{(n)}[s]
 =\left(1+\frac{3\delta\mu}{\mu_0}+\frac{3(\delta\mu)^2}{\mu_0^2}+\frac{(\delta\mu)^3}{\mu_0^3}\right)J_{\mu_0}^{(n)}[s]\,.
 \label{eq:holonomy-n-vertex}
\end{equation}
Since the one-point functions vanish, each source vertex has at least two external legs. At three points all three legs must meet at one vertex. At four points a holonomy line can join two quadratic vertices, as shown in Figure~\ref{fig:npoint-diagrams}.

\paragraph{Holonomy averages.}
Before taking the logarithm in~\eqref{eq:exact-pair}, a product of $r$ two-derivative tree vertices carries the weight $\avN{\mu^{3r}}/\mu_0^{3r}$. At large chemical potential the source-free grand potential of the ABJM theory is $J_\mu[0]=\tfrac13\mathcal C_0\mu^3+\mathcal B_0\mu+A(k)$, with $A(k)$ given in~\eqref{eq:intro-constant-map}. We then evaluate the weights using the Airy moments
\begin{equation}
 \sfm_p(N)\equiv\avN{\mu^p}=\frac{(-\partial_N)^pZ_N[0]}{Z_N[0]}\,,\qquad
 \mathcal C_0\,\sfm_{p+2}=(N-\mathcal B_0)\,\sfm_p-p\,\sfm_{p-1}\,.
 \label{eq:gen-moments}
\end{equation}
Differentiating the integral~\eqref{eq:intro-transform} with respect to $N$ brings down a factor of $-\mu$. The recursion relation follows directly from integrating a total derivative,
\begin{equation}
 \begin{aligned}
 0&=\frac{1}{Z_N[0]}\int_{C_\mu}\frac{\dd\mu}{2\pi\rmi}\,
     \frac{\dd}{\dd\mu}\!\left(\mu^p\,\rme^{J_\mu[0]-N\mu}\right)\\
  &=\bigavN{p\,\mu^{p-1}+\mu^p\bigl(\mathcal C_0\mu^2+\mathcal B_0-N\bigr)}\\
  &=p\,\sfm_{p-1}+\mathcal C_0\,\sfm_{p+2}-(N-\mathcal B_0)\,\sfm_p\,.
 \end{aligned}
\end{equation}
For $p=0$ the first term vanishes and $\sfm_0=1$, so $\mathcal C_0\sfm_2(N)=N-\mathcal B_0$. At $\mu=\mu_0$ we set $N=\bar N$ using the zero-source mean~\eqref{eq:intro-corrected N} and write $\sfm_p=\sfm_p(\bar N)$. With $x=\mathcal C_0^{-1/3}(\bar N-\mathcal B_0)$ as in~\eqref{eq:intro-ct-exact}, the Airy integral and the recursion give
\begin{equation}
 \begin{aligned}
 \sfm_1&=-\mathcal C_0^{-1/3}\frac{\Ai'(x)}{\Ai(x)}\,,\qquad
 \sfm_2=\mu_0^2\,,\qquad
 \sfm_3=\mu_0^2\sfm_1-\frac{1}{\mathcal C_0}\,,\\
 \sfm_4&=\mu_0^4-\frac{2\sfm_1}{\mathcal C_0}\,,\qquad
 \sfm_6=\mu_0^6-\frac{6\mu_0^2\sfm_1}{\mathcal C_0}+\frac{4}{\mathcal C_0^2}\,.
 \end{aligned}
 \label{eq:gen-moments-explicit}
\end{equation}
Expanding the Airy ratio at large flux gives
\begin{equation}
 \begin{aligned}
 \sfm_1&=\mu_0+\frac{1}{4\mathcal C_0\mu_0^2}-\frac{5}{32\mathcal C_0^2\mu_0^5}+O(\mu_0^{-8})\,,\\
 \sfm_3&=\mu_0^3-\frac{3}{4\mathcal C_0}-\frac{5}{32\mathcal C_0^2\mu_0^3}+\frac{15}{64\mathcal C_0^3\mu_0^6}+O(\mu_0^{-9})\,.
 \end{aligned}
 \label{eq:gen-moment-series}
\end{equation}

\paragraph{Three-point functions.}
By~\eqref{eq:gen-cumulants}, $W_N^{(3)}=\bigavN{J_\mu^{(3)}}$. A three-point coefficient therefore transforms just like the two-point coefficient in Section~\ref{sec:reduced-collective}. If the $\mu$-dependent part of $G_\mu^{(3)}$ is $g_3\mu^3+g_1\mu$, the projection replaces it by $g_3\sfm_3+g_1\sfm_1$ and leaves the constant term unchanged. Using~\eqref{eq:gen-moment-series} gives
\begin{equation}
 G_{\bar N}^{(3)}-G_{\mu_0}^{(3)}=-\frac{3g_3}{4\mathcal C_0}+\frac{g_1}{4\mathcal C_0\mu_0^2}-\frac{5g_3}{32\mathcal C_0^2\mu_0^3}+O(\mu_0^{-5})\,.
 \label{eq:gen-linear-rule}
\end{equation}
For the three-graviton vertex, contracting the two holonomy legs of the $3(\delta\mu)^2/\mu_0^2$ term gives the seagull in Figure~\ref{fig:npoint-diagrams}. Contracting the linear term $3\delta\mu/\mu_0$ with $j_3(\delta\mu)^3/3!$ gives the tadpole. As in~\eqref{eq:diagrams}, the two-derivative action gives
\begin{equation}
 W_{\bar N}^{(3)}=\frac{\sfm_3}{\mu_0^3}J_{\mu_0}^{(3)}
 =\left(1 - \frac{3}{\mu_0^2\chi} + \frac{3j_3}{2\mu_0\chi^2} + O(\mu_0^{-6})\right)J_{\mu_0}^{(3)}\,.
 \label{eq:cubic-holonomy}
\end{equation}
The relative correction $-3/(4\mathcal C_0\mu_0^3)$ gives the first term in~\eqref{eq:gen-linear-rule} and shifts the normalization~\eqref{eq:treecT} by $-32/\pi^2$. The eight-derivative vertex $g_1\mu$ has only one holonomy leg, so at one loop it contributes only through the tadpole. The last term in~\eqref{eq:gen-linear-rule} comes from two holonomy loops on the $g_3\mu^3$ vertex.

\paragraph{Four-point functions.}
At fixed holonomy $J_{\mu_0}^{(4)}$ includes both contact and exchange Witten diagrams. At fixed flux two quadratic vertices also contribute. Keeping the two-derivative tree vertices in~\eqref{eq:gen-cumulants} gives
\begin{equation}
 W_{\bar N}^{(4)}=\frac{\sfm_3}{\mu_0^3}\,J_{\mu_0}^{(4)}
 +\frac{\sfm_6-\sfm_3^2}{2\mu_0^6}\bigl(J_{\mu_0}^{(2)}\bigr)^2\,.
 \label{eq:gen-rules}
\end{equation}
Taking one factor of $3\delta\mu/\mu_0$ from each quadratic vertex gives $(\sfm_6-\sfm_3^2)/\mu_0^6=9D_{\delta\mu}/\mu_0^2+O(\mu_0^{-6})$. This is the single holonomy exchange in Figure~\ref{fig:npoint-diagrams}. With $D_{\delta\mu}=-1/\chi$ from~\eqref{eq:collectivepropagator},
\begin{equation}
 \left.\bigl(W_{\bar N}^{(4)}-J_{\mu_0}^{(4)}\bigr)\right|_{\rm tree}
 =\frac12\left(\frac{3}{\mu_0}\right)^2 D_{\delta\mu}\bigl(J_{\mu_0}^{(2)}\bigr)^2
 =-\frac{9}{2\mu_0^2\chi}\bigl(J_{\mu_0}^{(2)}\bigr)^2\,.
 \label{eq:holonomy-exchange}
\end{equation}
Since $J_{\mu_0}^{(2)}$ scales as $\mu_0^3$ and $\chi$ as $\mu_0$, the exchange is of order $\mu_0^3$, just like the quartic tree vertex. For the unnormalized connected correlators we thus find at tree level\footnote{A similar subtraction was obtained in the context of string theory on AdS$_3$ by performing a Legendre transform of the generating functional \cite{Kim:2015gak}.}
\begin{equation}
 G^{(4)}_{\mu_0}(1,2,3,4)
 =G^{(4)}_{\bar N}(1,2,3,4)
 +\frac{9}{\mu_0^2\chi}\sum_{(ij)(kl)}G^{(2)}_{\bar N}(i,j)\,G^{(2)}_{\bar N}(k,l)\,.
 \label{eq:tree-four-holonomy}
\end{equation}
The two-point functions agree at tree level, so the quadratic action fixes the entire difference.

\subsection{Cluster decomposition}
\label{sec:cluster}

In each fixed-$N$ CFT on the boundary we assume cluster decomposition. To test that it holds we will separate the pairs $(1,2)$ and $(3,4)$ by a distance $R$ while keeping the separation within each pair fixed. For operators with vanishing one-point functions we have
\begin{equation}
 \begin{aligned}
 \lim_{R\to\infty}G^{(4)}_{N}(1,2,3,4)&=0\,,\\
 \lim_{R\to\infty}G^{(4)}_{\mu}(1,2,3,4)
 &=\bigl\langle G^{(2)}_N(1,2)\,G^{(2)}_N(3,4)\bigr\rangle_\mu
 -\bigl\langle G^{(2)}_N(1,2)\bigr\rangle_\mu
  \bigl\langle G^{(2)}_N(3,4)\bigr\rangle_\mu\,.
 \end{aligned}
 \label{eq:cluster-limits}
\end{equation}
The flux sum~\eqref{eq:rank-average} gives the second line. For the stress tensor at separated points,
\begin{equation}
 \langle T_{ij}(x_1)T_{kl}(x_2)\rangle_N
 =\frac{3\avN{c_T}}{32\pi^2 |x_{12}|^6}\,\mathcal I_{ij,kl}(x_{12})\,,
 \label{eq:cluster-TT-position}
\end{equation}
where $x_{12}=x_1-x_2$ and
\begin{equation}
 \mathcal I_{ij,kl}(x)
 =\frac12\bigl[I_{ik}(x)I_{jl}(x)+I_{il}(x)I_{jk}(x)\bigr]
 -\frac13\delta_{ij}\delta_{kl}\,,\qquad
 I_{ij}(x)=\delta_{ij}-2\frac{x_i x_j}{x^2}\,.
 \label{eq:cluster-TT-inversion}
\end{equation}
Omitting contact terms and the momentum delta function, the Fourier transform of~\eqref{eq:cluster-TT-position} is $(\avN{c_T}/256)\,p^3\Pi_{ij,kl}(\boldsymbol p)$. At tree level both ensembles give $c_T^{(0)}(\mu_0)$, reproducing~\eqref{eq:tree-TT-correlator}.

For the four-point function of the stress tensor the crossed products decay as $R^{-12}$. For the remaining terms we suppress the indices (writing $T_i=T(x_i)$) such that the terms in the second line~\eqref{eq:cluster-limits} take the form
\begin{equation}
 \lim_{R\to\infty}\langle T_1 T_2 T_3 T_4\rangle_{\mu}
 =\left[\sum_{N\geq0}p_N(\mu)\,\avN{c_T}^2-\avmu{c_T}^2\right]
 \left(\frac{3}{32\pi^2}\right)^2
 \frac{\mathcal I(x_{12})\mathcal I(x_{34})}{|x_{12}|^6|x_{34}|^6}\,.
 \label{eq:cluster-TTTT}
\end{equation}
At $\mu=\mu_0$ we expand the two terms in brackets about the mean rank $\bar N$ of~\eqref{eq:intro-corrected N}. The rank variance is $\left.\partial_\mu^2 J_\mu[0]\right|_{\mu_0}=2\mathcal C_0\mu_0=\chi$ by~\eqref{eq:collectiveaction}. Using~\eqref{eq:intro-ct-radius} gives
\begin{equation}
 \begin{aligned}
 \sum_{N\geq0}p_N(\mu_0)\,\avN{c_T}^2
 &=\langle c_T\rangle_{\bar N}^2+\frac{256}{\pi^2}c_T^{(0)}+O(\mu_0)\,,\\
 \langle c_T\rangle_{\mu_0}^2
 &=\langle c_T\rangle_{\bar N}^2+\frac{64}{\pi^2}c_T^{(0)}+O(\mu_0)\,.
 \end{aligned}
 \label{eq:cluster-ct-moments}
\end{equation}
Using~\eqref{eq:treecT}, we find that the leading contribution violating cluster decomposition at fixed holonomy $\mu_0$ is
\begin{equation}
 \begin{aligned}
 \lim_{R\to\infty}\langle T_1 T_2 T_3 T_4\rangle_{\mathrm{tree},\mu_0}
 &=\frac{192}{\pi^2}c_T^{(0)}
 \left(\frac{3}{32\pi^2}\right)^2
 \frac{\mathcal I(x_{12})\mathcal I(x_{34})}{|x_{12}|^6|x_{34}|^6}\\
 &=\frac{9}{\mu_0^2\chi}\,
 \langle T_1 T_2\rangle_{\mathrm{tree},\mu_0}
 \langle T_3 T_4\rangle_{\mathrm{tree},\mu_0}\,.
 \end{aligned}
 \label{eq:cluster-TTTT-tree}
\end{equation}
At fixed flux $N=\bar N$, the holonomy exchange diagram in Figure~\ref{fig:npoint-diagrams} cancels this contribution and restores cluster decomposition,
\begin{equation}
 \lim_{R\to\infty}\langle T_1 T_2 T_3 T_4\rangle_{\mathrm{tree},\bar N}
 =\left[\frac{9}{\mu_0^2\chi}+\left(\frac{3}{\mu_0}\right)^2 D_{\delta\mu}\right]
 \langle T_1 T_2\rangle_{\mathrm{tree},\mu_0}
 \langle T_3 T_4\rangle_{\mathrm{tree},\mu_0}=0\,.
 \label{eq:cluster-TTTT-cancellation}
\end{equation}

Beyond tree level, clustering constrains the source dependence of the constant map $\mathcal A(s)$. For general local sources we assume that the large-$\mu$ expansion of the grand potential in~\eqref{eq:intro-potentials} holds through order $\mu^0$, which follows from power counting of derivative corrections and the absence of zero-modes in the background with $S^3$ boundary. We do allow for undetermined inverse powers of $\mu$. The saddle contribution from the cubic and linear terms to the fixed-flux free energy is $2\cF(s)[N-\mathcal B(s)]^{3/2}/(3\sqrt{\mathcal C_0})$. Expanding in the integer rank $N$ and including the Gaussian determinant gives, up to source-independent terms,
\begin{equation}
 \begin{aligned}
 F_N(s)&=F_N^{(0)}\cF(s)-\sqrt{\frac{N}{\mathcal C_0}}\,\cF(s)\,\mathcal B(s)-\phi(s)+ \mathcal O(\frac{1}{\sqrt{N}})\,,\qquad \phi(s) = \mathcal A(s) + \frac12\log\cF(s)\,.
 \end{aligned}
 \label{eq:gen-phi}
\end{equation}
We impose cluster decomposition at each order in the large-$N$ expansion. At order $N^{1/2}$ this constrains the combination $\cF(s)\,\mathcal B(s)$. For supersymmetric squashing, substituting $\cF(b)=(b+b^{-1})^2/4$ and $\mathcal B(b)$ from~\eqref{eq:intro-squashing-coefficients} gives
\begin{equation}
 \cF(b)\,\mathcal B(b)=\left(\frac{k}{24}-\frac{2}{3k}\right)\cF(b)+\frac1k\,.
\end{equation}
For more general sources, $\cF(s)\,\mathcal B(s)$ may contain additional terms whose connected correlators already satisfy cluster decomposition.

At order $N^0$, clustering constrains $\phi(s)=\mathcal A(s)+\tfrac12\log\cF(s)$. For sources with vanishing one-point functions, expanding around $\cF(0)=1$ gives
\begin{equation}
 \phi_4=\mathcal A_4+\frac12\cF_4-\frac14\cF_2^2\,,
\end{equation}
where subscripts denote the degree in the sources. Since the connected correlators generated by both $\phi_4$ and $\cF_4$ cluster, $\mathcal A_4$ must contain the factorized contribution $\tfrac14\cF_2^2$. More generally, clustering fixes $\mathcal A(s)$ to be $-\tfrac12\log\cF(s)$ up to a functional whose connected correlators cluster.

This analysis in fact gives an interesting result showing how local correlators are more involved than their integrated counterparts. Again focussing on the stress-tensor, we have that the second contribution in the potential expansion of \eqref{eq:exact-pair} equals $W_N^{(2)}=-\tfrac{\pi^2}{64}\avN{c_T}\,\cF_2$. Expanding the flux sum~\eqref{eq:exact-pair} to fourth order and using~\eqref{eq:intro-ct-exact} gives the factorized contribution to the four-point function
\begin{equation}
 \begin{aligned}
 J_\mu^{(4)}\Big|_{\mathrm{fact}}
 &=\frac12\left[\bigl\langle(W_N^{(2)})^2\bigr\rangle_\mu
 -\bigl\langle W_N^{(2)}\bigr\rangle_\mu^2\right]\\
 &=\Bigl(\mathcal C_0\mu^3+\frac{\mu}{k}+\frac14+\frac{\pi^2}{8k\mu}+O(\mu^{-2})\Bigr)\cF_2^2\,.
 \end{aligned}
 \label{eq:gen-factorized}
\end{equation}
In~\eqref{eq:intro-ct-radius} the first correction to $\tfrac{\pi^2}{64}\avN{c_T}$ is $\mu_0(N)/k$, and its variance fixes the $1/\mu$ term in~\eqref{eq:gen-factorized}. Since $N=\mathcal C_0\mu_0(N)^2+\mathcal B_0$, a rank fluctuation $\delta N=N-\bar N$ changes $\mu_0(N)/k$ by $\delta N/(2k\mathcal C_0\mu)$ to first order, giving
\begin{equation}
 \frac12\left\langle\left(\frac{\delta N}{2k\mathcal C_0\mu}\right)^2\right\rangle_\mu
 =\frac{2\mathcal C_0\mu}{2(2k\mathcal C_0\mu)^2}
 =\frac{\pi^2}{8k\mu}\,.
 \label{eq:cluster-inverse-power}
\end{equation}
At large pair separation this term survives while the connected four-point function at fixed $N$ vanishes by~\eqref{eq:cluster-limits}. The truncation at order $\mu^0$ for local two- and three-point functions thus breaks down at four points. Remarkably, the cubic form of the grand potential for supersymmetric squashing implies that the corresponding integrated correlators truncate at order \(\mu^0\) at arbitrarily high point. Thus, for the supersymmetric deformations, the non-polynomial contributions to the local correlators must cancel in the corresponding integrated correlators.

\subsection{The flat-space limit}
\label{sec:higher-point-flat-space}

We found in~\eqref{eq:tree-four-holonomy} that the local four-point functions distinguish the two ensembles already at tree level. We subsequently ask whether this distinction survives in the eleven-dimensional flat-space scattering amplitude. To do so we will use the fixed-$N$ Mellin representation of $\langle SSSS\rangle$~\cite{Zhou:2017zaw,Chester:2018aca}. Here $S$ is the dimension-one scalar superprimary of the stress-tensor multiplet in ABJM theory at $k=2$. The flat-space limit probes eleven-dimensional supergraviton scattering with four-dimensional momenta and transverse polarizations selected by $S$~\cite{Chester:2018aca}.

With a common source for $S$, supersymmetry fixes $\langle SS\rangle_N$ to scale with $\avN{c_T}$ in the same way as $\langle TT\rangle_N$ in~\eqref{eq:cluster-TT-position}~\cite{Agmon:2017xes,Binder:2018yvd}. To apply~\eqref{eq:rank-average} to a normalized four-point function we restore the factor $\avN{c_T}^2$ before summing over ranks and divide by $\avmu{c_T}^2$ afterwards. In the connected correlator the three products of normalized two-point functions thus appear with a common coefficient, the relative variance of $c_T$. Using~\eqref{eq:cluster-ct-moments} gives
\begin{equation}
 \frac{\Var_\mu(c_T)}{\avmu{c_T}^2}
 =\frac{\sum_{N\geq0}p_N(\mu)\,\avN{c_T}^2}{\avmu{c_T}^2}-1
 =\frac{192}{\pi^2\avmu{c_T}}+O\bigl(\avmu{c_T}^{-5/3}\bigr)\,.
 \label{eq:higher-variance}
\end{equation}
For a Mellin coefficient proportional to $\avN{c_T}^{-r}$, expansion about the mean gives
\begin{equation}
 \avN{c_T}^{-r}
 \quad\longmapsto\quad
 \frac{\sum_{N\geq1}p_N(\mu)\,\avN{c_T}^{2-r}}{\avmu{c_T}^2}
 =\avmu{c_T}^{-r}\left[1+\frac{(2-r)(1-r)}{2}
 \frac{\Var_\mu(c_T)}{\avmu{c_T}^2}+\cdots\right]\,.
 \label{eq:higher-mellin-transform}
\end{equation}
The $N=0$ sector contributes no insertions. For $r=1,2$, all corrections arising from rank fluctuations upon changing ensembles vanish in~\eqref{eq:higher-mellin-transform}. In particular, the overall coefficient of the tree-level supergravity Mellin amplitude for the connected four-point function $\langle SSSS\rangle$ is $32/(\pi^2\avN{c_T})$~\cite{Chester:2018aca}. Applying~\eqref{eq:higher-mellin-transform} with $r=1$ thus simply replaces this coefficient by $32/(\pi^2\avmu{c_T})$.

For the flat-space scattering amplitude, we take $L/\ell_p\to\infty$ at fixed $\ell_p$ and momenta. In particular, we take the Mellin variables large, $s=L^2\tilde s$ and $t=L^2\tilde t$, with $(\tilde s,\tilde t)$ held fixed. The internal volume supplies an additional factor of \(L^7\) in the extraction of the eleven-dimensional amplitude~\cite{Penedones:2010ue,Chester:2018aca}. By~\eqref{eq:treecT}, a term of order $c_T^{-r}$ with leading Mellin degree $a$, including the polarization factor, scales as
\begin{equation}
 L^7\left(\frac{\lp}{L}\right)^{9r}L^{2a}\ \propto\ L^{2a+7-9r}\,.
 \label{eq:higher-flat-scaling}
\end{equation}
The variance correction in~\eqref{eq:higher-mellin-transform} leaves the Mellin degree unchanged and supplies nine extra powers of $\lp/L$. For example, the $R^4$ interaction has $r=5/3$ and $a=4$~\cite{Chester:2018aca}. Its relative correction $-\Var_\mu(c_T)/(9\avmu{c_T}^2)$ multiplies the same degree-four structure at order $c_T^{-8/3}$, so it scales as $L^{2\cdot4+7-24}=L^{-9}$ and vanishes. At matched mean rank the relative shift in~\eqref{eq:intro-ct-difference} has the same suppression. Thus the two ensembles give the same flat-space amplitude at these orders.

\section{Discussion}
\label{sec:discussion}

We studied how the choice of bulk ensemble affects holographic correlation functions, comparing the ensemble at fixed three-form holonomy $\mu$ with that at fixed conjugate flux $N$. For concreteness, we focused on transverse traceless metric fluctuations around the $\mathrm{AdS}_4\times S^7/\mathbb Z_k$ background, where the bulk Witten diagram calculation can be compared directly with localization results for the stress-tensor two-point coefficient $c_T$ in ABJM theory. Comparing at $N=\bar N$ and $\mu=\mu_0$, we find
\begin{equation}
 \langle c_T\rangle_{\bar N}-\langle c_T\rangle_{\mu_0}
  = -\frac{32}{\pi^2} + 8 \left( \frac{\ell_p}{L}\right)^6 - \frac{10 k}{3} \left( \frac{\ell_p}{L} \right)^9  + \mathcal O\left(\left( \frac{\ell_p}{L}\right)^{15}\right)\,.
\end{equation}
The bulk origin of the leading difference can be traced to two one-loop diagrams (seagull and tadpole in Figure \ref{fig:collective}) involving the constant holonomy mode. These diagrams are absent at fixed holonomy and arise upon integrating over this mode in the fixed-flux ensemble. The first subleading difference arises from an eight-derivative correction to the tadpole diagram, while the second correction originates from two-loop diagrams involving the holonomy mode, whose vertices are determined entirely by the two-derivative action. Both corrections agree with the corresponding terms in the large-$N$ expansion of the localization result.

More generally, for operators with vanishing one-point functions, the same mechanism governs the leading ensemble dependence of two- and three-point functions. Four points are the minimum number of insertions required for a single holonomy line to connect two nonvanishing source vertices, which already gives a difference at tree level. This contribution has an interesting physical interpretation. In the grand canonical ensemble, fluctuations of the rank correlate pairs of operators even at arbitrarily large separation, leading to a violation of cluster decomposition. The additional Witten diagram in the fixed-flux ensemble precisely cancels this contribution, restoring the clustering expected of a single boundary CFT. We found that imposing cluster decomposition in the canonical ensemble puts an interesting non-trivial constraint on the grand canonical potential and correlation functions. Additionally, we found that while the integrated correlators generated by supersymmetric squashing are polynomial in $\mu$ in perturbation theory, this property need not extend to local correlators, as illustrated by the $1/\mu$ term in the connected four-point function of the stress tensor. Thus in the grand canonical ensemble this imposes a stringent constraint on the integrated correlators, as all contributions at each inverse power of $\mu$ must cancel upon integration.

Finally, we showed that the ensemble dependence of holographic correlation functions disappears from the eleven-dimensional flat-space scattering amplitude at generic momenta, to the orders considered here, upon taking the flat-space limit of the Mellin amplitude~\cite{Penedones:2010ue,Chester:2018aca}.

\section*{Acknowledgements}
We thank Chris Beem, Nikolay Bobev, Shai Chester, Fri{\dh}rik Gautason, and Silviu Pufu for useful discussions. This work was supported by the STFC Consolidated Grant ST/X000575/1 and the UK Engineering and Physical Sciences Research council grant number EP/Z000106/1. We have made use of OpenAI's GPT models for supervised calculations and reviewing the manuscript.

\appendix
\section{Quadratic fluctuation action}
\label{app:metric-vertices}

We use the gauge and fluctuation variables of Section~\ref{sec:offshell-vertices}. Boundary-preserving gauge transformations remove the longitudinal vector and scalar metric components, with residual zero modes treated separately. The trace fluctuation $\tau$ remains. The common quantum measure includes the York-decomposition Jacobian and the full Faddeev--Popov determinant.

The dimensionless $f$ is shorthand for a derivative of $c_3$ using the fixed background volume, not an independent propagating scalar. All indices are raised with $\bar g$. Define
\begin{equation}
 \begin{aligned}
 H^\mu{}_{\nu}&=\bar g^{\mu\rho}h_{\rho\nu}\,,\qquad
 \tau=\operatorname{tr}H\,,\qquad
 \mathcal D=\sqrt{\det(1+H)}\,,\\
 q_2&=h_{\mu\nu}^{\mathrm{TT}}h_{\mathrm{TT}}^{\mu\nu}\,.
 \end{aligned}
 \label{eq:raw-determinant}
\end{equation}
The bulk part of~\eqref{eq:reducedaction} in these variables equals
\begin{equation}
 \begin{split}
 I_{4,\mathrm{bulk}}=\frac1{2\kappa_4^2}\int\vol_{\bar g}\,
 \bigg[&-\mathcal D R[\bar g+h]
 +\frac{63}{2}\mathcal D\,g^{\mu\nu}\partial_\mu u\partial_\nu u\\
 &-\frac{21}{2L^2}\mathcal D e^{-9u}
 -\frac9{2L^2}\frac{e^{21u}}{\mathcal D}(1+f)^2\bigg] .
 \end{split}
 \label{eq:raw-exact-action}
\end{equation}
Expanding the determinant through quadratic order gives
\begin{equation}
 \begin{aligned}
 \mathcal D&=1+\frac\tau2+\frac{\tau^2}{16}-\frac{q_2}{4}+O(3)\,,\\
 \mathcal D^{-1}&=1-\frac\tau2+\frac{3\tau^2}{16}+\frac{q_2}{4}+O(3)\,.
 \end{aligned}
 \label{eq:raw-determinant-series}
\end{equation}

Expanding~\eqref{eq:reducedaction} through quadratic order gives
\begin{equation}
 I_4=\frac1{2\kappa_4^2}\int\vol_{\bar g}
       \left[\mathcal L_0^{\mathrm{full}}+\mathcal L_1^{\mathrm{full}}+\mathcal L_2^{\mathrm{full}}+O(3)\right]
       +I_{\partial,4}\,.
 \label{eq:raw-expansion}
\end{equation}
These are the complete densities in the additive local fields $(h^{\mathrm{TT}},\tau,u,f)$. Replacing every fluctuation by its hatted counterpart gives the local densities of $Q_n$ in~\eqref{eq:offshell-Q-expansion}; the reference background is the same. Each density is homogeneous of the indicated degree, with no additional factorials. The original boundary action remains $I_{\partial,4}$. The first two densities are
\begin{equation}
 \mathcal L_0^{\mathrm{full}}=-\frac3{L^2}\,,\qquad
 \mathcal L_1^{\mathrm{full}}=\frac34\bar\nabla^2\tau-\frac9{L^2}f\,.
 \label{eq:raw-background-linear}
\end{equation}
The linear variation is a boundary term: its metric part is the displayed divergence, and $-9\int f\,\vol_{\bar g}/L^2=(3i/L)\int\dd c_3$. The quadratic density is
\begin{equation}
 \begin{aligned}
 \mathcal L_2^{\mathrm{full}}={}&
 \frac14\bar\nabla_\rho h_{\mu\nu}^{\mathrm{TT}}
             \bar\nabla^\rho h_{\mathrm{TT}}^{\mu\nu}
 -\frac12\bar\nabla_\rho h_{\mu\nu}^{\mathrm{TT}}
             \bar\nabla^\nu h_{\mathrm{TT}}^{\mu\rho}
 -\frac3{32}(\bar\nabla\tau)^2
 +\frac{63}{2}(\bar\nabla u)^2\\
 &+\frac1{L^2}\left[
       \frac32q_2-\frac32\tau^2+\frac{189}{2}\tau u
       +\frac92\tau f-\frac{2835}{2}u^2-189uf-\frac92f^2\right]\\
 &+\bar\nabla_\rho\left[
       h_{\mathrm{TT}}^{\mu\nu}\bar\nabla_\mu h_{\mathrm{TT}}^\rho{}_{\nu}
       -\frac12h_{\mathrm{TT}}^{\rho\nu}\bar\nabla_\nu\tau
       -\frac12\bar\nabla^\rho q_2\right] .
 \end{aligned}
 \label{eq:raw-quadratic}
\end{equation}
The full coupled quadratic density defines the internal propagators, even though the external source is TT.

For interpreting the quadratic mixing, the form-dependent terms can be grouped using $\eta=f+21u-\tau/2$. The electric coefficient is
\begin{equation}
 e^{21u}\star_g F_4=\frac{3i}{L}\,
       \frac{e^{21u}(1+f)}{\mathcal D}
 =\frac{3i}{L}[1+\eta+O(2)]\,.
 \label{eq:raw-momentum}
\end{equation}
Only upon varying $c_3$ does one obtain $\dd\eta=0$ at linear order. Setting this constant to zero would select a fixed-flux fluctuation sector. Gauge fixing does not impose this condition: under a linearized diffeomorphism, $\delta f=\bar\nabla\cdot\epsilon$ and $\delta\tau=2\bar\nabla\cdot\epsilon$, so $\eta$ is invariant. Along the collective holonomy direction~\eqref{eq:offshell-scale-chart}, the linear variations are $f=\delta\mu/\mu_0$, $u=\delta\mu/(3\mu_0)$ and $\tau=12\delta\mu/\mu_0$, giving $\eta=2\delta\mu/\mu_0$. Imposing $\eta=0$ in advance would remove this direction.

After integration by parts the TT bulk operator is $-\bar\nabla^2-2/L^2$, with no quadratic mixing with $\tau$, $u$ or $c_3$. The curvature commutator in the second derivative contraction of~\eqref{eq:raw-quadratic} contributes $-2q_2/L^2$, combining with the displayed $3q_2/(2L^2)$. Its total derivatives contribute to the quadratic boundary action.

\bibliographystyle{JHEP}
\bibliography{references}
\end{document}